%% file: Sam_1-v8.tex
\documentclass[
 aip,
 preprint,
 amsmath,
 amssymb,
 numbers,
 jap,
 citeautoscript,
 superscriptaddress,
]{revtex4-2}
\usepackage{graphicx}     
\usepackage{dcolumn}      
\usepackage{bm}          
\usepackage{mathptmx}    
\usepackage{siunitx}    

\DeclareSIUnit{\Hz}{Hz}
\newcommand{\rtHz}{\mathrm{Hz}^{1/2}}
\DeclareSIUnit{\MHz}{MHz}
\DeclareSIUnit{\kHz}{kHz}
\DeclareSIUnit{\nV}{nV}
\DeclareSIUnit{\fA}{fA}
\DeclareSIUnit{\pF}{pF}
\DeclareSIUnit{\fF}{fF}
\DeclareSIUnit{\nF}{nF}
\usepackage{subcaption}   
\usepackage{textcomp}

\usepackage{xcolor}      
\usepackage[hidelinks]{hyperref} 
\usepackage{booktabs}



\definecolor{draftmark}{rgb}{0.72,0.15,0.15}
\definecolor{slotgray}{rgb}{0.45,0.45,0.45}

\newcommand{\kB}{k_{\mathrm{B}}}
\newcommand{\Yin}{Y_{\mathrm{in}}}

\makeatletter
\long\def\@makecaption#1#2{%
  \par
  \vskip\abovecaptionskip
  \begingroup
    \small\rmfamily
    \samepage
    \flushing
    \let\footnote\@footnotemark@gobble
    \@make@capt@title{#1}{#2}\par
  \endgroup
  \vskip\belowcaptionskip
}%
\makeatother

\graphicspath{{figs/}{figs/}}

\begin{document}

\title{Noise, precision, and speed in Schottky barrier mapping by ballistic
electron emission microscopy}

\author{S. Lilak} 
\altaffiliation[Present address: ]{Edwards Vacuum, Albany, NY, USA.}
%\affiliation{Sandia National Laboratories, Albuquerque, NM, 87185 USA}

\author{D. Mehta}
\thanks{S.\ Lilak and D.\ Mehta contributed equally to this work.} 
%\affiliation{Sandia National Laboratories, Albuquerque, NM, 87185 USA}
%\thanks{S.\ Lilak and D.\ Mehta contributed equally to this work.} 

\author{L. Diaz}
%\affiliation{Sandia National Laboratories, Albuquerque, NM, 87185 USA}
\author{E. M. Anderson}
%\affiliation{Sandia National Laboratories, Albuquerque, NM, 87185 USA}
\author{S. W. Schmucker}
\affiliation{Sandia National Laboratories, Albuquerque, NM, 87185 USA}

\author{K. Saini}
\altaffiliation[Present address: ]{Yale University, New Haven, CT, USA.}
\affiliation{\mbox{Department of Chemistry and Biochemistry, University of Texas at El Paso, USA}}

\author{C. T. Harris}
\affiliation{Center for Integrated Nanotechnologies, Sandia National Laboratories, Albuquerque, NM, 87185 USA}

\author{D. M. Campbell}
\affiliation{Sandia National Laboratories, Albuquerque, NM, 87185 USA}

\author{C. R. Allemang}
\affiliation{Sandia National Laboratories, Albuquerque, NM, 87185 USA}

\author{M. P. Lilly}
\affiliation{Center for Integrated Nanotechnologies, Sandia National Laboratories, Albuquerque, NM, 87185 USA}

\author{S. Misra}
\affiliation{Sandia National Laboratories, Albuquerque, NM, 87185 USA}

\author{E. Bussmann}
\email{ebussma@sandia.gov}
\affiliation{Sandia National Laboratories, Albuquerque, NM, 87185 USA}
\affiliation{Center for Integrated Nanotechnologies, Sandia National Laboratories, Albuquerque, NM, 87185 USA}

\date{\today}
\begin{abstract}
\small
Ballistic electron emission microscopy (BEEM) extends scanning tunneling microscopy (STM) to map subsurface metal--semiconductor Schottky barriers with 1~nm spatial resolution and 10~meV energy precision, resolving how barrier inhomogeneity correlates with defects and disorder. Mapping is slow, however, because each point is a sequential small-current measurement whose signal-to-noise ratio limits both speed and precision. We adapt a commercial ultrahigh-vacuum (UHV) variable-temperature STM for quantitative BEEM and develop a circuit model that identifies noise-mitigation strategies for the measurement circuit. The system reaches a practical noise floor of $5~\mathrm{fA}/\mathrm{Hz}^{1/2}$ over a 1.7~kHz equivalent noise bandwidth, close to the transimpedance amplifier (TIA) limit set mainly by the Johnson noise of its 1~G$\Omega$ feedback resistor. Noise gain from 55~pF of stray and input capacitance, including $\sim\!0.2$~m of coaxial wiring into the UHV system, contributes less. In practice, the sample itself, a Schottky diode or a capacitor, usually dominates, through the Johnson noise of its resistance and the TIA noise-gain peaking driven by its capacitance. For Schottky barrier diodes at $T=300$~K, we routinely achieve meV-scale barrier precision at 1~ms per point across hundreds of repeat spectra at a single location, and 11~meV (median) across a 1~$\mu$m$^2$, $256\times256$ spectra barrier map acquired in under an hour, which resolves nanoscale barrier inhomogeneity. Our model and noise analysis should aid groups building BEEM hardware to study Schottky barrier inhomogeneity in new semiconductor materials and devices.
\end{abstract}

\maketitle

\section{Introduction}
\label{sec:intro}

The Schottky barrier formed where a metal meets a semiconductor sets the energy cost of moving charge through the interface, and so affects the efficiency and reliability of diode and transistor devices for power electronics, sensors,
communications, and quantum hardware\cite{Blaabjerg2023,deLeon2021}.  Interface-wide analyses almost always treat the barrier as one number for the whole contact, although realistic interfaces vary laterally owing to factors such as local defects, grain structure, and
interfacial chemistry, and this inhomogeneity drives device-to-device
variability that confounds device-level models~\cite{Brillson2024,Xu2023,Buzio2020,Morgan1996}. Conventional analysis infers barrier inhomogeneity from its net effects on
interface-wide electrical measurements, chiefly through the diode ideality
factor and its temperature sensitivity~\cite{Werner1991, Tung1992, Sze2007}. Ideality factors above 1 indicate effects beyond ideal thermionic emission, motivating further study of the barrier.  Such models represent an inhomogeneous contact as parallel conduction through
either a presumed Gaussian barrier distribution
(Werner--G\"uttler~\cite{Werner1991, Wong2020, Nickson2026, Mudiyanselage2026}) or discrete low-barrier patches (Tung~\cite{Tung1992}). 
Although both models offer plausible explanations for nonideal diode behaviors, checking Werner--G\"uttler or Tung's latent barrier distributions using spatial and energy-resolved measurements is generally an open problem with significant value for microelectronics development~\cite{Im2001}. 

\begin{figure*}[t!]
  \includegraphics[width=0.9\textwidth]{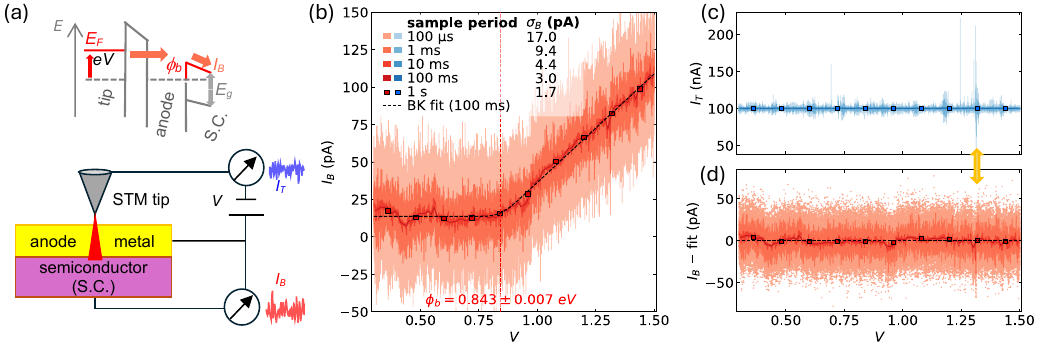}%
  \caption{\label{fig:1}%
  An overview of BEEM spectroscopy with realistic noise. (a) A schematic for concurrent
  STM and BEEM measurements. The STM feedback loop maintains
  a fixed DC $I_T$ dressed by noise
  fluctuations (blue). Top: BEEM spectroscopy energy picture, where $E_g$ denotes semiconductor (S.C.) band gap. During a measurement, the noise floor is set primarily by noise (red) sourced by the sample and BEEM measurement circuit, with additional noise injected from the $I_T$ fluctuation for $eV>\phi_b$.
  (b) A representative BEEM spectrum from a Au/Si Schottky diode with a barrier
  height, $\phi_b = 0.843\pm0.007$~eV (100~ms sampling period, Table~\ref{tab:uncertainty}), determined by a least-squares fit to the
  BK model. The data are plotted with boxcar averaging during various sampling periods to illustrate the sampling bandwidth sensitivity of the BEEM noise root-mean-square value, $\sigma_B$. Simultaneous noise time series measured in (c) $I_T$, and (d) $I_B$ channels during BEEM spectrum acquisition. Here, we estimate the $I_B$ noise as the residuals, $I_B-$~fit. Here, as in most cases that we have observed, the noise amplitude is roughly constant throughout a measurement, with some $I_T$-to-$I_B$ correlation evident for large $I_T$ excursions (orange arrow). }

\end{figure*}

To measure spatially and energy-resolved barrier distributions, ballistic
electron emission microscopy (BEEM) offers unmatched nanometer spatial
resolution and meV energy precision~\cite{Kaiser1988, Talin1994,
Talin1994_PtSi, Prietsch1995, Rogers2019, Wong2020, Rogers2021}. In BEEM, a modified scanning tunneling
microscope (STM) injects hot ($\sim$1--10~eV) electrons from a voltage ($V$) biased tip through the electrode metal and into the buried interface beneath, where a current, $I_B$, is transmitted into the semiconductor for energies, $eV$, above the local barrier, Fig.~\ref{fig:1}(a), yielding an $I_B(V)$ spectrum~\cite{BellKaiser1996,Kaiser1988,Narayanamurti2001}. Fitting each spectrum, Fig.~\ref{fig:1}(b), to accepted BEEM physics models, e.g., the Bell--Kaiser (BK) or Ludeke--Prietsch (LP) models~\cite{Bell_Kaiser_BEEM, Kaiser1988, Prietsch1991, Ludeke1991}, returns a local $\phi_b$. Repeating spectra and fitting on a grid converts the STM into a barrier-mapping instrument with about 1~nm spatial and $\sim$10~meV energy resolution\cite{Nolting2018,Bell2016}, over temperatures (mK to $>300$~K) that commercial STMs already provide. BEEM and STM share a limit on data throughput from the sequential nature of scanned probe microscopy, plus noise and practical bandwidth [Fig.~\ref{fig:1}(b)--(d)], but differences in the measurement circuits motivate examination of the structure of noise in the measurement, which is the focus here.

Ballistic electron emission microscopy barrier mapping yields unique insight into inhomogeneous Schottky barrier distributions in relation to interface defects and disorder across diverse semiconductor platforms~\cite{Prietsch1995, Narayanamurti2001,Bell2016, Balsano2016,Buzio2020,Im2001}. 
These distributions enable tests of the models behind nonideal diode analysis. On the same Au/$\beta$-Ga$_2$O$_3$ device, the Werner--G\"uttler Gaussian width of 103~meV exceeds the 63~meV measured by BEEM~\cite{Buzio2020}, and for Au/p-MoS$_2$ the macroscopic width exceeds the nanoscale 20~meV by an order of magnitude~\cite{Wong2020}. Im and Pelz show ideal and highly nonideal Pd/n-6H-SiC(0001) diodes have nearly identical barrier distributions, so the Tung patch model reproduces the nonideal diode only with unphysical patch distributions. They infer instead a broad intrinsic distribution plus a few large extrinsic defects~\cite{Im2001}, consistent with electron-beam-induced-current imaging that traces nonideal 4H-SiC diodes to discrete crystal defects~\cite{Skromme2000}.
BEEM has many other applications~\cite{Yi2009, Bell2016, Kemerink2001, Bannani2008,
Stollenwerk2007, Filatov2014, Goh2016, Wong2014, Junay2016, Filatov2018,
Buzio2024, Wong2026, Dehaghani2026}, e.g., barrier mapping in
metal/oxide/semiconductor and ferromagnetic stacks~\cite{Rogers2019,Stollenwerk2007}. 

The main limitation on BEEM barrier mapping is throughput. BEEM is inherently sequential, acquiring spectra one tip position and one bias sequence at a time. A dense barrier distribution requires tens of thousands of spectra on a regular grid~\cite{Rogers2021}. A compounding challenge is measuring $I_B$ itself, Fig.~\ref{fig:1}(a), which is at most a small fraction (often $\ll1\%$) of the tunneling current, $I_T$, here 100~nA in Fig.~\ref{fig:1}(b), owing to scattering in the anode metal. Typically, $I_B$ is read through a high-gain transimpedance amplifier (TIA), whose noise floor and bandwidth, Fig.~\ref{fig:1}(b)--(d), fix how fast a usable spectrum can be taken. Overall, a measurement can cost hours to days, a burden shared with other scanning probes~\cite{Liu2024}, limiting exploration, exploitation, and practical use cases of BEEM.

Noise in scanning probes is not a new concern. On the STM side, studies such as that of Ge, Ovadia, and Hoffman give a
systematic account of the noise sources that limit scanning tunneling
spectroscopy and of the measures that suppress them, from instrument
design~\cite{Misra2013,Wong2020STM} to the vibration isolation a low-noise facility requires\cite{Ge2019,Gong2021}. On the BEEM side, Prietsch's review recognizes that the sample is itself a noise source: amplifier input-voltage noise, $\sim$60~nV/Hz$^{1/2}$ for the best devices of the day, acts on the sample resistance to produce a BEEM-current noise, from which he draws the design rule that the sample resistance should sit well above 1~M$\Omega$ to keep that noise below 1~pA; he also places the preamplifiers inside the vacuum chamber, next to tip and sample, to minimize pickup noise and ground loops\cite{Prietsch1995}. That identifies primary noise mechanisms but stops short of a quantitative model, and it predates the modern practice of siting a commercial TIA outside the chamber. Beyond a few rules of thumb, the noise in BEEM remains largely uncharacterized. 

Here, we show that treating the BEEM retrofit as a noise-engineering problem buys both speed and energy resolution. We develop a circuit model of the BEEM
measurement that puts all four noise sources on a common input-referred
footing, and use it to isolate the dominant noise mechanisms, which include
noise-gain peaking---the amplification of the TIA's input voltage noise by stray
capacitance at its input---alongside Johnson-like noise from the sample's
resistance. We validate the model experimentally against various shunt resistances and capacitances, and against Schottky barrier diodes, which have both. 
The model quantifies concrete design rules: shorten the coaxial run into the vacuum
system, and raise sample resistance while lowering junction capacitance. With a short coaxial run on a Scienta Omicron VT-XA STM, we reach a practical noise floor of 5~fA/Hz$^{1/2}$ with no sample connected, near the nominal 4.3~fA/Hz$^{1/2}$
TIA limit, which is set mainly by the Johnson noise of its 1~G$\Omega$ feedback resistor. Applied to a Au/Si Schottky diode, the instrument yields at least 10~meV barrier precision at $T = 300$~K and 1~ms per point, limited by the Johnson noise due to the diode, and $256\times256$-spectrum barrier maps showing nanoscale barrier inhomogeneity (48~meV standard deviation).

\section{Model: noise impacts and sources}
\label{sec:model}

\subsection{Noise impacts Schottky barrier precision}
\label{sec:noise-impact}
In BEEM spectroscopy, an interface potential-energy barrier, e.g., a Schottky or
metal-oxide-semiconductor (MOS) barrier, appears as the threshold where ballistic
current, $I_B(V)$, first becomes detectable as the sample-tip voltage, $V$, is swept to
raise the tip Fermi energy, $eV$, far ($\gg \kB T$) above the barrier height,
$\phi_b$ [Fig.~\ref{fig:1}(a) top]. One standard approach to pinpoint the barrier is nonlinear regression on $I_B(V)$, Fig.~\ref{fig:1}(b), against a BEEM physics model, e.g., the Bell--Kaiser (BK) or Ludeke--Prietsch (LP) models~\cite{Bell_Kaiser_BEEM, Prietsch1991,
Nolting2018, Rogers2019, Gerbi2023}, both described in detail in review
literature~\cite{Prietsch1995, Narayanamurti2001, Bell2016}. Noise links BEEM speed and energy precision because uncertainty in $\phi_b$ is a fit standard error, $u_b$, which increases with the root-mean-square noise, $\sigma_B$. For example, the $I_B(V)$ spectrum in Fig.~\ref{fig:1}(b) clearly exhibits current noise (up to $\sigma_B=17$~pA)  that is a substantial fraction of the overall detected maximum $I_B\simeq100$~pA at $V_{\max}=1.5$~V. Table~\ref{tab:uncertainty} shows $u_b$ and $\sigma_B$ decreasing with sampling period, $t$.

To estimate fitted barrier uncertainty due to noise, we use the
near-threshold limits of the BK and LP models, which obey power laws,
$I_B = I_0 + A\,I_T(eV-\phi_b)^p$ ($p=1,2,~\text{or}~5/2$) for $eV>\phi_b$ and $I_B = I_0$ below, where $A$ is the BEEM transmission (in eV$^{-p}$, the fraction of $I_T$ collected per unit excess energy for $p=1$, the quantity Kaiser and Bell call $R$~\cite{Kaiser1988}) and $I_0$ is the measured offset (e.g., amplifier offset) of the sub-barrier current. The model fit parameters are
$A$, $\phi_b$ and $I_0$ to $N=N_a+N_b$ measured $I_B$ points, with $N_a$ spaced evenly over a span
$U = eV_{\max}-\phi_b$ above threshold and $N_b$ below it. The exponent $p$ depends on how carriers are
collected: $p=1$ for the original one-dimensional BK form, in which any
electron with enough total energy crosses the barrier; $p=2$ for BK with
transverse-momentum conservation; and $p=5/2$ for LP, which adds
quantum-mechanical transmission at the interface~\cite{Kaiser1988,Ludeke1991,Yi2009}. 

Inverting the fit's Fisher information matrix gives the fit $\phi_b$ standard error (Cram\'er--Rao
bound)~\cite{Seber1989,Kay1993}, in response to noise $\sigma_B$:
\begin{equation}
u_b = 2\sqrt{2p-1}\,\frac{\sigma_B}{I_{\max}}\frac{U}{\sqrt{N_a}}
\sqrt{\frac{p^{2}+(p+1)^{2}\rho}{(p-1)^{2}+(p+1)^{2}\rho}},
\label{eq:sigmavb}
\end{equation}
with $\rho = N_b/N_a$ and $I_{\max}\equiv A\,I_TU^{p}$. For $N_b\to\infty$, i.e., $I_0$ offset is known and fixed, the square root is unity and
Eq.~\eqref{eq:sigmavb} reduces to the inverse signal-to-noise ratio at the top
of the sweep times $U/\sqrt{N_a}$. 
The known-offset prefactors are then 2, $2\sqrt{3}$ and 4, for $p=1,2,~\text{and}~5/2$, respectively. For
$p=1$ the offset cannot be separated from $\phi_b$ without sub-barrier points
($u_b\to\infty$ as $N_b\to0$). Note that the Eq.~\eqref{eq:sigmavb} estimate assumes
independent white current noise of RMS amplitude $\sigma_B$, and serves primarily to illustrate that $u_b\propto\sigma_B$. We use the one-dimensional BK form throughout,
for which, with $N_a\simeq N_b\simeq N/2$ as is typical,
$u_b \approx \sqrt{10}\,(\sigma_B/I_{\max})\,U/\sqrt{N}$.
Assuming white noise, $\sigma_B \propto t^{-1/2}$ for sampling period
$t$, halving $u_b$ by averaging alone costs a factor of four in acquisition
time, whereas $u_b$ falls in direct proportion to the noise floor. In reality, Fig.~\ref{fig:1} and Table~\ref{tab:uncertainty} reveal that slower noise,
primarily small $1/f$ noise, averages down less efficiently, so precision costs substantially more time. Table~\ref{tab:uncertainty} shows that the measured fit uncertainty follows the Eq.~\eqref{eq:sigmavb} estimate and exceeds it by 10--20\%. The time-cost for achieving precision motivates a detailed analysis of
the noise, and mitigation efforts, in the BEEM measurement circuit.

\begin{table}[h!]
\caption{Bell--Kaiser 1-D model ($p=1$) fits to $N=100$ evenly spaced points of the BEEM $I_B(V)$ spectrum in Fig.~\ref{fig:1} at four sampling periods $t$, compared with Eq.~\eqref{eq:sigmavb}.
}

\label{tab:uncertainty}
\begin{ruledtabular}
\begin{tabular}{rcccc}
$t$ & $\sigma_B$ (pA) & $\phi_b$ (eV) & fit $u_b$ (meV) & Eq.~\eqref{eq:sigmavb} (meV) \\
\hline
100~\textmu s & 17.0 & 0.818 & 40.7 & 36.0 \\
1~ms          & 9.4  & 0.843 & 20.7 & 18.6 \\
10~ms         & 4.4  & 0.846 & 11.4 & 9.4  \\
100~ms        & 3.0  & 0.843 & 7.2  & 6.4  \\
\end{tabular}
\end{ruledtabular}
\end{table}

\subsection{Noise model for the BEEM circuit}
\label{sec:noise-model}
\begin{figure}[h!]
  \includegraphics[width=0.45\textwidth]{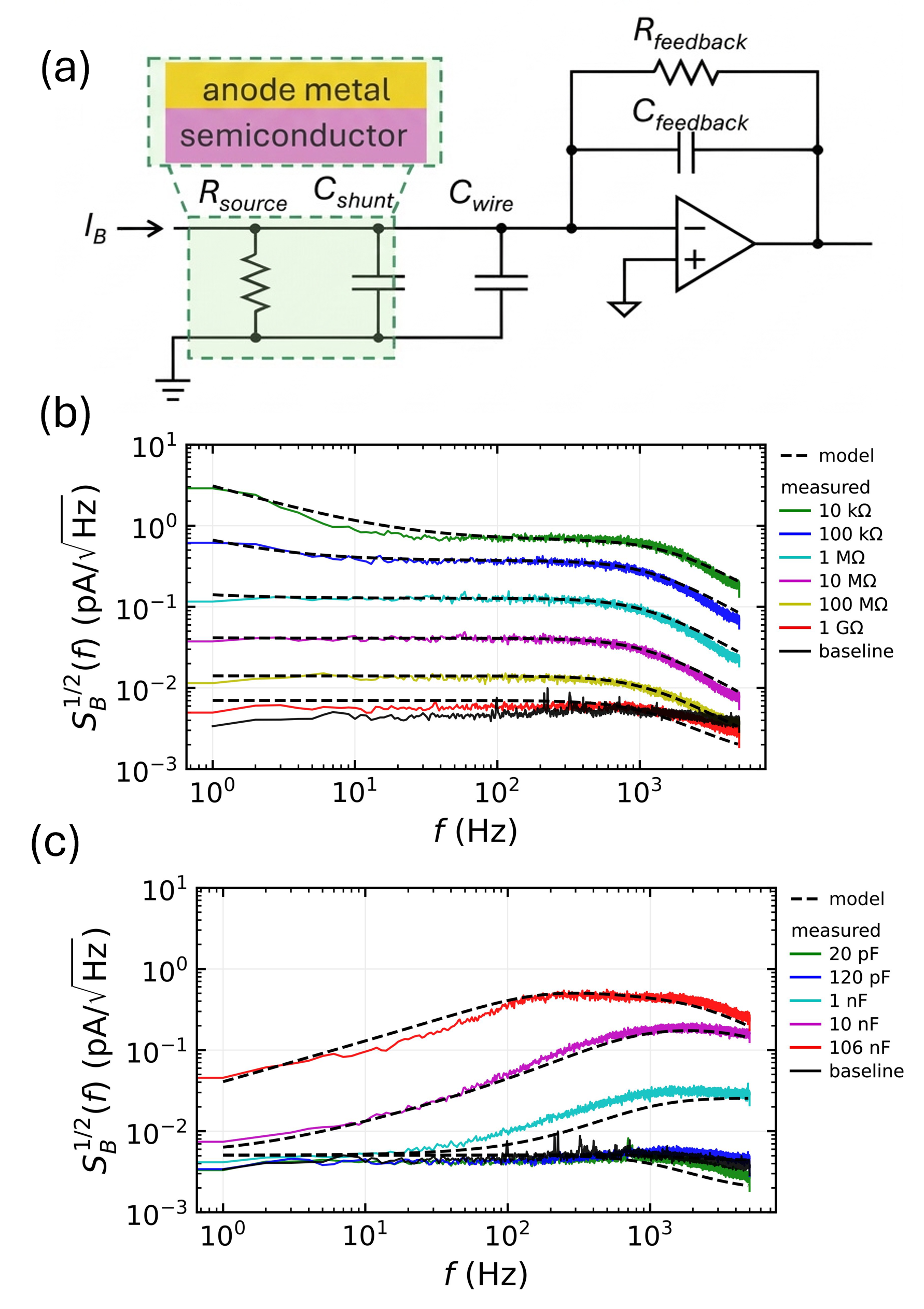}%
  \caption{\label{fig:2}%
  (a) A BEEM circuit SPICE model.  Input-referred current noise amplitude spectral densities, $S_B^{1/2}(f)$, from the TIA for discrete components: (b) resistors and (c) capacitors to isolate the effects of these inputs. }
\end{figure}

We start with a noise model, implemented in a Simulation Program with Integrated Circuit Emphasis (SPICE) simulator, that sets out the design principles, and noise concerns, behind our hardware.
The BEEM measurement is similar to photodiode current amplification, and we use a 
transimpedance set-up, Fig.~\ref{fig:2}(a), where the BEEM current ($I_{B}$) takes the place of a photocurrent. The TIA is embodied by an op amp with an RC feedback network.\cite{Graeme1995,HorowitzHill2015,Kay2012}
To model this circuit's noise performance, we treat the Schottky barrier diode as a resistor ($R_{source}$) in parallel with a capacitance ($C_{shunt}$), which is the sum of the junction and bond-pad capacitances and so varies with the sample design. In parallel with both is a fixed capacitance ($C_{wire}$) from the coaxial cable and vacuum hardware that carry the BEEM current to the op amp, together with the input capacitance of the amplifier.
We also assume that the BEEM current is the only component of the tunneling current that passes through the diode.\cite{Sze2007,RhoderickWilliams1988}
The selected gain sets the feedback resistor ($R_{feedback}\equiv R_f$) and capacitor ($C_{feedback}\equiv C_f$) in parallel with the
amplifier. The high-impedance feedback resistor, combined with the large shunt
capacitance ($C_{shunt}$) that rolls off the impedance of the diode, gives a complex response
to the input noise voltage of the op amp.

Our SPICE model provides rules for how various design choices might affect
the noise floor in a BEEM experiment. To establish model validity and refine
expectations for our hardware's quantitative noise response, we measure the
response of our TIA to various input resistors and capacitors (discrete
components in a Pomona box) simulating the BEEM sample and shunt capacitance.
We measure the noise amplitude
spectral densities, $S_B^{1/2}(f)$, and total integrated output RMS noise, and compare them with the SPICE predictions in Fig.~\ref{fig:2}(b) and (c).

The TIA is modeled as a single-pole amplifier with a gain--bandwidth product of \SI{300}{MHz}, an open-loop gain $A_{\mathrm{vol}} = 1.3\times10^{5}$, a voltage noise of $e_n(f)=e_{n0}\sqrt{1+f_c/f}$ with $e_{n0}=\SI{3.5}{nV}/\rtHz$ with the $1/f$ corner near \SI{300}{Hz}.  A feedback capacitance $C_{feedback}=\SI{145}{fF}$ reproduces the $f_f = 1/(2\pi R_fC_f)$ $\approx\SI{1.1}{kHz}$ amplifier bandwidth, observed as the roll-off of the baseline above \SI{1}{kHz} in Fig.~\ref{fig:2}(b). We take an effective white current noise $i_n=\SI{3}{fA}/\rtHz$, which with the Johnson noise of the feedback resistor ($\SI{4.1}{fA}/\rtHz$) reproduces the measured noise floor of about $\SI{5}{fA}/\rtHz$. This is slightly above the $\SI{4.3}{fA}/\rtHz$ that the manufacturer specifies for the amplifier~\cite{FEMTO_DLPCA200}. The equivalent noise bandwidth of this single-pole response is $(\pi/2)f_f\approx\SI{1.7}{kHz}$. We define $\Yin(f)$ as the total admittance at the amplifier input: that of the device under test, in parallel with approximately \SI{55}{pF} from the coaxial cable, vacuum hardware, and amplifier input (denoted as $C_{wire}$ in Fig.~\ref{fig:2}(a)). We define the input-referred current noise spectral density as the output voltage noise density divided by $R_f$, so it retains the amplifier roll-off above $f_f$:

\begin{equation}
  \begin{split}
  S_B^{1/2}(f) = \frac{|g|}{\sqrt{1+(f/f_f)^2}}
  \Bigl[\,&4\kB T\,\mathrm{Re}(Y_{\mathrm{in}}) + \frac{4\kB T}{R_f} + i_n^2 \\
  &+ e_n^2\,\bigl|Y_{\mathrm{in}} + Z_f^{-1}\bigr|^2\Bigr]^{1/2} ,
  \end{split}
  \label{eq:SI}
\end{equation}

where $Z_f=R_f\parallel C_f$ is the feedback impedance and $g = [1+(1+Z_fY_{\mathrm{in}})/A_{\mathrm{vol}}(f)]^{-1}$ is the closed-loop correction for the finite
open-loop gain $A_{\mathrm{vol}}(f)$ of the amplifier, with $g\approx 1$ except for the \SI{10}{\kilo\ohm}
resistor and the largest capacitors. The bracket contains the current-noise sources at the input node including: the thermal (Johnson) noise of the device, $4\kB T\,\mathrm{Re}(\Yin)$; the Johnson noise of the feedback resistor, $4\kB T/R_{feedback}$; and the amplifier current noise, $i_n$. The last term is the amplifier voltage noise, $e_n$, acting on the entire input admittance (equivalent to the noise gain $(1+Z_f\Yin)$ divided by $Z_f$), which grows with the input capacitance. Equation~(\ref{eq:SI}) reproduces the LTspice simulation results to within $0.1\%$ at all frequencies.

A modeled resistor input reproduces the measured spectra in two regimes (Fig.~\ref{fig:2}(b)). For $R \lesssim \SI{10}{\mega\ohm}$ the spectrum is white at the thermal level $\sqrt{4\kB T/R}$, and it decreases toward the high-resistance limit as $1/\sqrt{R}$. The \SI{10}{\kilo\ohm} resistor is an exception: its noise gain, $1+R_{feedback}/R \approx 10^5$, is comparable to the open-loop gain, so the output noise falls to about half the thermal level. Near $R = R_{feedback} = \SI{1}{\giga\ohm}$ the resistor's Johnson noise falls to that of the feedback resistor, $\sqrt{4\kB T/R_{feedback}}\approx\SI{4.1}{\fA}/\rtHz$ at \SI{300}{K}, which together with the amplifier current noise and the input-capacitance term sets the baseline that the spectra converge to. The model also captures the low-frequency rise in the measured curves for $R \lesssim \SI{100}{\kilo\ohm}$ following the $1/f$ voltage noise acting on the source resistance, which adds a current noise $e_n/R$.

Ideal capacitors without thermal noise simply convert the amplifier voltage noise to current, with noise growing linearly with frequency and capacitance: $i_C = e_n\,\omega C$. For the largest capacitor (\SI{106}{\nano\farad}) the noise saturates near $e_n A_{\mathrm{vol}}/R_{feedback}$, because the noise gain $1+Z_f\Yin$ outpaces the open-loop gain, a behavior our model reproduces  (Fig.~\ref{fig:2}(c)). The measured noise exceeds this ideal model by up to a factor of about 1.7 for the \SI{1}{\nano\farad} capacitor between about 100 and \SI{500}{Hz}, and by up to about 25\% for the \SI{10}{\nano\farad} capacitor. Thermal noise from dielectric loss in the capacitors, which the ideal model omits, would account for most of this excess with a loss tangent of about 0.01. For the \SI{106}{\nano\farad} capacitor, the measured noise instead falls 25--35\% below the model over about 10-\SI{50}{Hz}.

\section{Experiment}
\label{sec:experiment}

\begin{figure*}
  \includegraphics[width=0.85\textwidth]{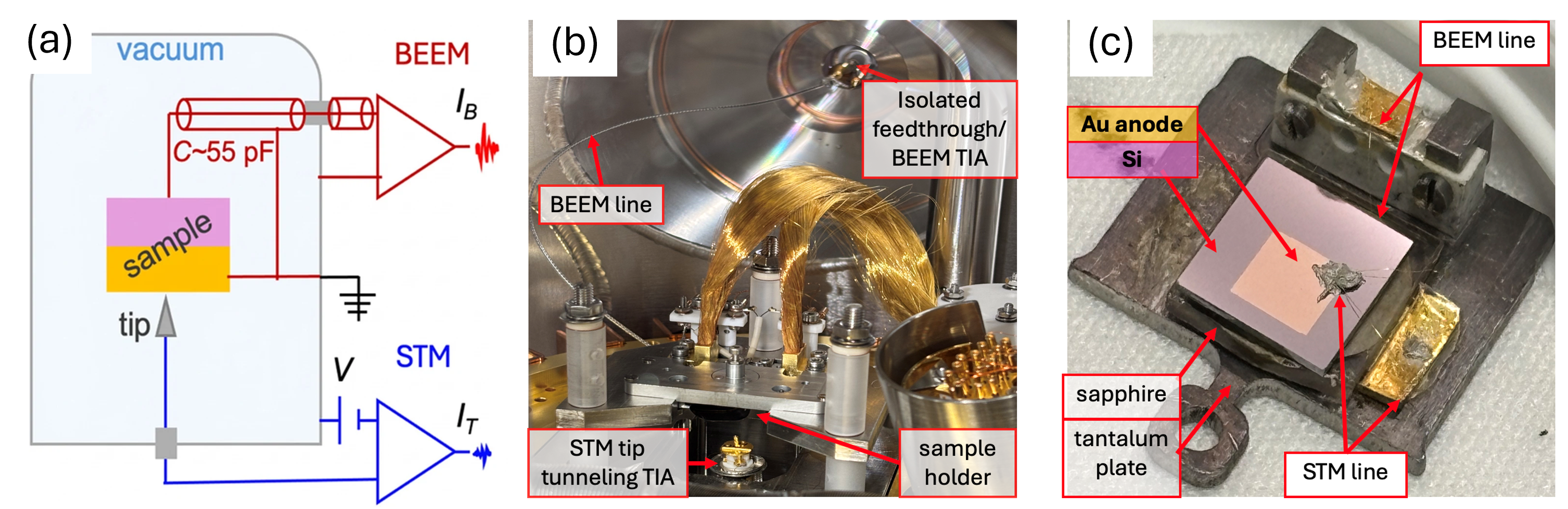}%
  \caption{\label{fig:3}%
  (a) A schematic of our BEEM measurement circuit. (b) A photograph of the STM vacuum chamber showing the layout of BEEM modifications. The BEEM TIA is secured to the outside chamber wall at the back of the
  photo. (c) A photograph of the Au/Si Schottky diode on top of a sapphire chip mounted to the sample plate with wire bonds for the STM current collected from the top of the diode and the BEEM current collected through the substrate. 
  }
\end{figure*}

We implement our BEEM circuit by modifying a Scienta Omicron VT-XA STM with
manufacturer-supplied hardware, optimized according to
principles from our circuit model. We connect the BEEM wire to one of the system's commercial four-point probe internal electrodes and route it to a floating BNC feedthrough using $\sim\!0.2$~m of Lake Shore Type SS coaxial cabling [Fig.~\ref{fig:3}(a) and (b)]. We mount sample devices on a Scienta Omicron four-electrode sample plate, as shown in Fig.~\ref{fig:3}(c). First, we mount a sapphire carrier chip to the sample plate using Torr Seal and/or H20E epoxies to electrically isolate the sample from the grounded sample
plate. Next, we glue the sample to the insulating carrier chip, and wire bonds connect the respective STM and BEEM lines to the metal bond pads on the sample surface. We measure the BEEM current with a FEMTO DLPCA-200 TIA, operated in low-noise mode at a gain of $10^{9}$~V/A, for which the manufacturer specifies an input current noise of 4.3~fA/Hz$^{1/2}$ at 100~Hz and a 1.1~kHz bandwidth~\cite{FEMTO_DLPCA200}, and record current and RMS noise with an Omicron Matrix DAC and a Tektronix 2 Series oscilloscope. We compute noise spectral densities from time-series data recorded by the Matrix DAC. With no sample connected, the measured noise floor of the installed system is about 5~fA/Hz$^{1/2}$ [baseline in Fig.~\ref{fig:4}(b) and Fig.~S1(e) of the \hyperref[sec:suppmat]{supplementary material}].

Our Schottky diodes for BEEM measurements comprise a Au anode electron-beam evaporated onto 1--10~$\Omega$~cm n-type Si (University Wafer). First, to form an ohmic contact to the Si, we implant arsenic (total dose of 10$^{16}$~cm$^{-2}$ at 70~keV with 7$^\circ$ tilt) and activate it during a field oxide regrowth (1000~$^\circ$C, 5~min). We strip this field oxide with an HF acid dip and deposit the Au anode metal. Then we deposit 100/2000~\AA{} Ti/Au to form bond pads for the ohmic and anode electrodes, which enable wire bonding from the substrate to the sample plate. The diodes in BEEM measurements have $4\times4$~mm$^2$ anodes of 20--25~nm-thick Au. The $I_B(V)$ spectra shown here come from numerous locations on two comparable Schottky barrier diodes. The maximum $I_B$ varies with the local transmission through the Au anode, from about 100~pA in Fig.~\ref{fig:1}(b) to about 1~nA in the repeated spectra of Sec.~\ref{sec:resolution-speed}, and this strongly affects the fit uncertainty, since $u_b\propto1/I_{\max}$ [Eq.~\eqref{eq:sigmavb}].

\section{Results}
\label{sec:results}
\subsection{Schottky barrier diode noise model \& measurements}

\begin{figure*}
  \includegraphics[width=\textwidth]{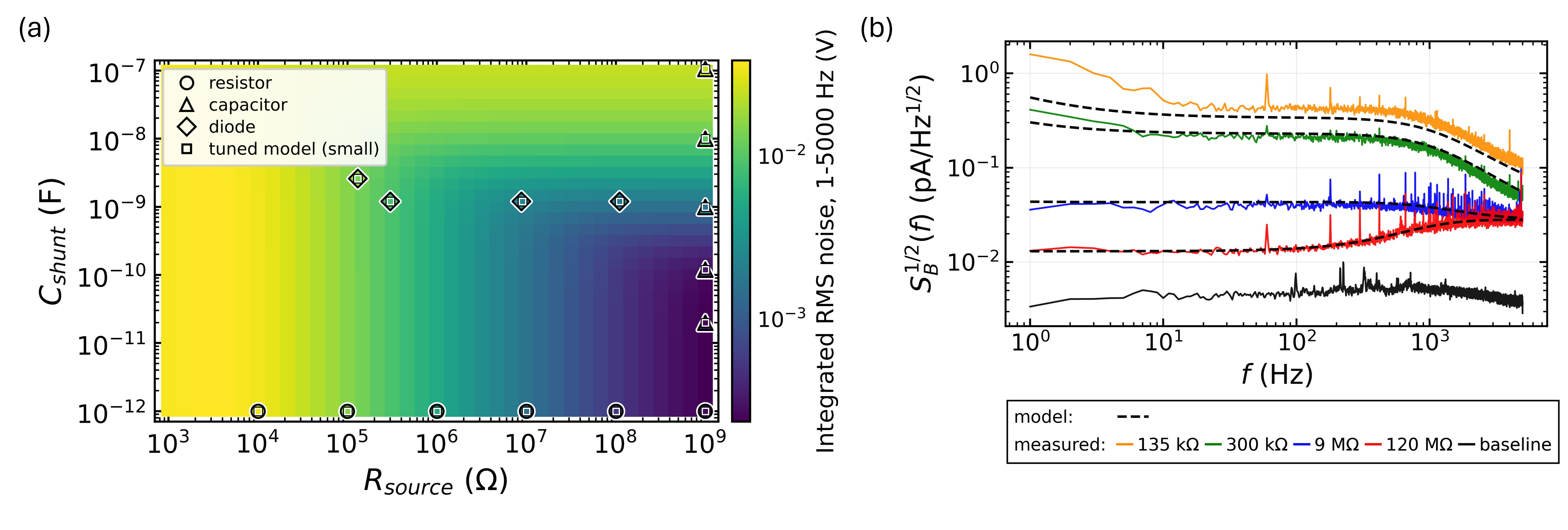}%
  \caption{\label{fig:4}% 
  (a) Integrated RMS output voltage noise for parallel combinations of $R_{source}$ and $C_{shunt}$ at the amplifier input, shown as a color map to illustrate the general limiting dependencies, with the measured (large points) and tuned model (small points; amplifier parameters as in Sec.~\ref{sec:noise-model}) device responses overlaid. (b) Input-referred current noise amplitude spectral densities, $S_B^{1/2}(f)$, of the BEEM hardware in the STM with microfabricated Schottky barrier diodes of various anode areas. The spectral peaks at specific frequencies, overwhelmingly 60~Hz harmonics that we attribute to distortions in the facility power, do not contribute significant noise power ($<10\%$).}
\end{figure*}

We model the Au/Si Schottky diodes as a parallel resistor and capacitor, $R_{source}\parallel C_{shunt}$ at the input node of the op amp. A single parallel $R$--$C$ is sufficient to model the diodes measured here. Modeling the output noise from more complex structures such as metal-oxide-semiconductor (MOS) capacitors requires additional components (see Sec.~S2 and Fig.~S2 of the \hyperref[sec:suppmat]{supplementary material}). At zero bias, shot noise and thermal noise reduce to the same expression, $4\kB T/R_{source}$, where $R_{source}=(\mathrm{d}I/\mathrm{d}V_d)^{-1}$ at diode bias $V_d=0$. Figure~S3(a) of the \hyperref[sec:suppmat]{supplementary material} shows 300 K probe station current and capacitance (inset) measurements of the diode with the lowest resistance, a typical diode used for the BEEM measurements in Figs.~\ref{fig:1} and~\ref{fig:5}. This diode has $R_{source}=\SI{135}{\kilo\ohm}$ and a series resistance of \SI{5.1}{\ohm}; its ideality factor and barrier are given in Sec.~\ref{sec:noise-evolution}. The resistance and capacitance are measured independently of the noise, so for this diode the model is a prediction, with no sample parameters adjusted to match its noise spectrum. The higher-resistance diodes in Fig.~\ref{fig:4} (\SI{300}{\kilo\ohm}, \SI{9}{\mega\ohm}, and \SI{120}{\mega\ohm}) are smaller devices, with 100, 25, and 5~\textmu m anodes, respectively [Fig.~S1(b)--(d)], whose $R_{source}$ we take from additional $I$--$V$ measurements [Fig.~S3(c)].

Figure~\ref{fig:4}(a) plots the integrated voltage noise ($V_{\mathrm{rms}} = R_f\bigl[\int_{} S_B(f)\,df\bigr]^{1/2}$), calculated by RMS summation of the noise sources across the frequency range in Fig.~\ref{fig:2}, as a function of the parallel resistance and capacitance components. We overlay discrete components as well as diodes, showing agreement between the measured (circles, resistors; triangles, capacitors; diamonds, diodes) and modeled (squares) values. In physical diodes with small shunt capacitances and moderate source resistances, noise is set by the thermal current noise of the equivalent resistor. As the equivalent capacitance increases, the amplifier voltage noise acting on the capacitance dominates the response. We show in Fig.~\ref{fig:4}(b) that the measured output noise amplitude spectral densities from our diodes loaded into the BEEM system are well reproduced by the model, except below about 10~Hz, where the \SI{135}{\kilo\ohm} diode lies up to a factor of three above it, and about 30\% above it at higher frequencies.
Figure~S1 shows estimates for the noise power contributors across the data in Fig.~\ref{fig:4}. Broadband noise of the kind described by the model accounts for at least 94\% of the integrated noise power in every diode, while 60~Hz harmonics and other discrete peaks contribute only a few percent. The noise is therefore set by the sample and the amplifier circuit, not by external effects, so the design rules from our model address the dominant sources.

The four terms of Eq.~(\ref{eq:SI}) explain these trends. Integrated from 1~Hz to 5~kHz with the parameters of Sec.~\ref{sec:noise-model}, and with $C_{shunt}\approx\SI{2.6}{nF}$ for the \SI{135}{\kilo\ohm} diode [measured, Fig.~S3(a)] and $\approx\SI{1.2}{nF}$ in total (junction plus bond pads) for the smaller diodes, Johnson noise of the device supplies 92\% of the modeled noise power for the \SI{135}{\kilo\ohm} diode, 46\% for the \SI{9}{\mega\ohm} diode, and 5\% for the \SI{120}{\mega\ohm} diode. The amplifier voltage noise supplies nearly all of the rest: 8\%, 54\%, and 94\%, respectively. It overtakes the Johnson noise above about 1.5~kHz for the \SI{9}{\mega\ohm} diode and 0.32~kHz for the \SI{120}{\mega\ohm} diode, which accounts for the rise of the \SI{120}{\mega\ohm} spectrum in Fig.~\ref{fig:4}(b). The feedback resistor and the amplifier current noise together supply about 1\% for every diode. They matter only for the bare circuit, where the feedback resistor supplies 55\%, the voltage noise 16\%, and the current noise 30\%.

\subsection{Noise evolution during BEEM spectroscopy}
\label{sec:noise-evolution}
\begin{figure*}[t]
  \includegraphics[width=0.9\textwidth]{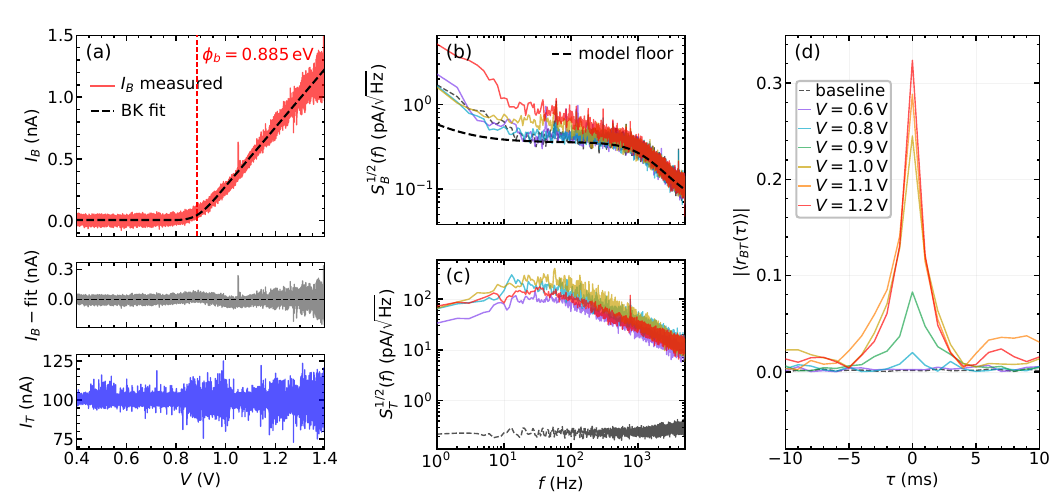}%
  \caption{\label{fig:5} Evolution of $I_B$ noise during BEEM spectroscopy, and $I_B$--$I_T$ correlations. (a) Simultaneous $I_B$ with its BK fit (top; the red dashed line marks the fitted $\phi_b=0.885$~eV), the residual $I_B-$~fit (middle), and $I_T$ (bottom), showing noise fluctuation across a voltage sweep. (b) Measured $I_B$ noise amplitude spectral densities, $S_B^{1/2}(f)$, at sample voltages $V=0.6$--1.2~V (colors as in (d)), with the modeled noise floor (black dashed). (c) Simultaneous $I_T$ noise amplitude spectral densities, $S_T^{1/2}(f)$, at the same voltages, with the baseline (gray dashed). The suppression of the $I_T$ noise at lower frequencies indicates the action of the STM $z$-feedback, while the roll-off at higher frequency indicates the feedback-loop bandwidth. (d) Magnitude of the record-averaged cross-correlation, $|\langle r_{BT}(\tau)\rangle|$, between simultaneous $I_B$ and $I_T$ versus lag $\tau$, at each $V$ and for the baseline (Sec.~S4 of the supplementary material), indicating that STM-injected noise becomes appreciable only as $eV>\phi_b$.}
\end{figure*}

First, we investigate the performance of our BEEM apparatus in Schottky barrier
spectroscopy, focusing on how noise changes across the sample-tip
$V$ sweep. The measurements in Figs.~\ref{fig:1} and~\ref{fig:5} use a typical Au/Si diode from Sec.~\ref{sec:experiment}, shown in
Fig.~\ref{fig:3}(c) attached to our BEEM sample mount. This diode's macroscopic $I(V)$ curve (Fig.~S3(a) of the supplementary material) indicates $\phi_b =
0.79\pm0.01$~eV and an ideality factor $n=1.16\pm0.01$ from a linear
regression fit to the diode (thermionic emission, versus Bell--Kaiser) equation. The ideality factor describes the whole junction and does not enter the BK fits to BEEM spectra, which return a local barrier; a value above 1 can indicate barrier inhomogeneity~\cite{Werner1991, Tung1992}. For the measured zero-bias resistance of $\simeq 135$~k$\Omega$, the diode's Johnson noise, $\sqrt{4\kB T/R_{source}} =
0.35$~pA/Hz$^{1/2}$ at $T=300$~K, dominates the noise baseline in these measurements.

During BEEM $I_B(V)$ sweeps, Fig.~\ref{fig:5}(a), we find two limits on noise
behavior, which follow intuitively from the measurement. (1) For
$eV\lesssim\phi_b$, the BEEM current noise RMS, $\sigma_B$, stays at its sub-threshold value, which we
denote $\sigma_0$. It is dominated by the diode Johnson noise and measures 17~pA over 5~kHz (Fig.~S1(a)), somewhat above the 13~pA of our model. The
amplitude spectral density, $S_B^{1/2}(f)$, follows the model above about 100~Hz, with excess noise at lower frequencies, Fig.~\ref{fig:5}(b). We detect no contributions
from $I_T$, or added noise gain from any additional tip-sample capacitance: $\sigma_B$ is 16.7~pA with the tip retracted and 17.0~pA while tunneling at $V=0.6$~V [Fig.~S4(d),(e)]. (2) As $eV>\phi_b$
and $I_B$ becomes measurable ($\gg\sigma_0$), there is additional noise
injected, Fig.~\ref{fig:5}(b) and (c) with the colors corresponding to each applied $V$ in the legend of Fig.~\ref{fig:5}, which grows in proportion to $I_B$ and
correlates with noise on $I_T$. At $V=1.2$~V, $\sigma_B$ rises to 19.1~pA [Fig.~S4(f)]. Figure~\ref{fig:5}(d) shows the measured $I_B$--$I_T$ time cross-correlation versus the time lag between
the two signals, $\tau$. The $I_B$--$I_T$ cross-correlation is negligible below the barrier,
and by a few hundred meV above $\phi_b = 0.885$~eV [Fig.~\ref{fig:5}(a)], the measured cross-correlation reaches $\sim0.3$, indicating a small but detectable noise
injection from $I_T$ into $I_B$. We compute $S_B^{1/2}(f)$, $S_T^{1/2}(f)$, and $r_{BT}$ in Figs.~\ref{fig:5}(b)--(d)
from sets of 20 paired $I_B$--$I_T$ time traces, each 1~s long and sampled at 10~kHz, with examples shown in Fig.~S4; Sec.~S4 of the supplementary material defines $r_{BT}$.
In practice, BK fits are typically made up to several hundred meV above
threshold~\cite{Prietsch1995}; our fits (Table~\ref{tab:uncertainty}, Fig.~\ref{fig:6}) use
$U\approx0.64$--$0.68$~eV with the linear ($p=1$) form. Within about 200~meV of threshold
the BK and LP forms cannot be distinguished within experimental error~\cite{Yi2009}, and
the fit range itself shifts the extracted barrier slightly~\cite{Prietsch1995}. The noise
injected from $I_T$ grows above $\phi_b$, as shown above, and so enters the upper part of
this range.

\subsection{Probing energy precision \textit{vs.} speed tradeoffs} 
\label{sec:resolution-speed}

\begin{figure*}
  \includegraphics[width=0.9\textwidth]{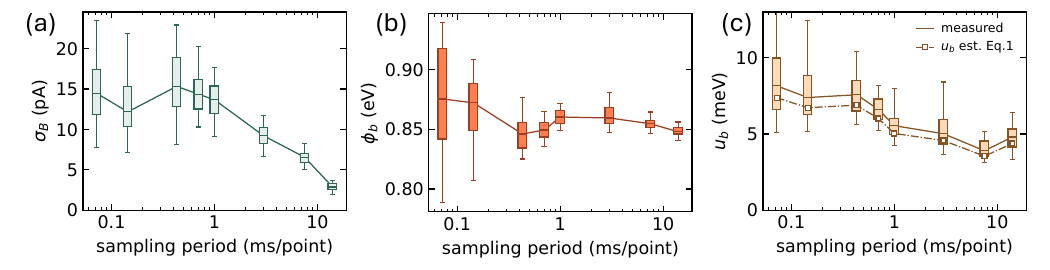}%  
  \caption{\label{fig:6}%
  Quantifying noise and barrier statistics versus sampling period by repeated (100 per condition) BEEM spectra at a single location on a Au/Si Schottky barrier diode. (a) The sub-barrier noise, $\sigma_B$ RMS versus sampling period. Note that point-to-point values are correlated for $<0.4$~ms sampling period owing to the 1.1 kHz TIA bandwidth. (b) Distributions of BK model Schottky barrier best-fit values (100 per sampling period). (c) Distributions of standard errors of the fits, $u_b$, showing how precision improves with sampling period (averaging). The 1~ms sampling period is that used for the barrier map in Fig.~\ref{fig:7}.
  }
\end{figure*}

Next, we assess how noise affects the BK model's best-fit Schottky barrier uncertainty, i.e., fit standard error, versus measurement sampling period for BEEM on a Au/Si diode. To quantify this, we use repeated $I_B(V)$ spectra at a single spatial location, and measure how the fit parameter distributions evolve with sampling period (averaging). To gather statistics, for each measurement sampling period we record 100 spectra and fit each to the BK model returning noise values and fit parameter distributions. Each spectrum has 51 evenly spaced points from $V=0.2$ to 1.5~V (26~mV steps), at $I_T=100$~nA and $T=300$~K. The $I_B(V)$ measurements, BK model fits, and various fit parameter statistics are shown in Figs.~S5--S7 of the \hyperref[sec:suppmat]{supplementary material}. Figure~\ref{fig:6}(a)--(c) shows the evolution of the noise and fit parameter statistics with the measurement sampling period. Figure~\ref{fig:6}(a) shows the distribution of baseline $\sigma_B$ values measured in the sub-barrier range (0.2--0.6~V) as a function of sampling period. The noise level diminishes with averaging for sampling periods $>1$~ms, i.e., as the overall measurement bandwidth becomes limited by sampling rate. Figures~\ref{fig:6}(b) and (c) show the distributions of the best-fit $\phi_b$ and of the corresponding standard error, $u_b$. In Fig.~\ref{fig:6}(c), we test Eq.~\eqref{eq:sigmavb} against the measured barrier uncertainty, and find agreement comparable to that in Table~\ref{tab:uncertainty}, capturing the trend in the uncertainty with noise. At 1~ms, $u_b\approx6$~meV here (Fig.~S7) against 20.7~meV in Table~\ref{tab:uncertainty}, mainly because $I_{\max}$ is about ten times larger, $\approx1$~nA (Fig.~S5) against $\approx100$~pA in Fig.~\ref{fig:1}(b). 

Note that the fit standard error, Fig.~\ref{fig:6}(c), is taken as our measure of precision, and this is similar, not identical, to the standard deviation of the measured barrier distribution indicated in Fig.~\ref{fig:6}(b). Note that owing to the proportionality in Eq.~\eqref{eq:sigmavb} between $u_b$, $\sigma_B$, and $1/I_{\max}$, such energy precision diminishes with increased noise or drops in $I_{\max}$ (naturally occurring spatial variation of transmission, turning down the $I_T$ set point, here $100$~nA). This result underlines the significance of the noise from a typical BEEM diode in setting precision in Schottky barrier mapping.

Equation~\eqref{eq:sigmavb} and the noise model together show how to optimize the BEEM signal. Where the diode's Johnson noise dominates, $\sigma_B$ falls as $R_{source}^{-1/2}$, so the first step is to raise $R_{source}$, e.g., with a smaller anode. In Fig.~\ref{fig:4}(b), the \SI{9}{\mega\ohm} diode has roughly a tenth of the noise density of the \SI{135}{\kilo\ohm} diode near 100~Hz. This gain ends once the amplifier voltage noise acting on $C_{shunt}$ and $C_{wire}$ takes over, as it does at high frequency for the \SI{120}{\mega\ohm} diode, so the bond pads and the coaxial run should also be kept small. Raising the $I_T$ set point increases $I_{\max}$ and so lowers $u_b$, but only while the noise injected from $I_T$ stays below the floor set by the sample.

\subsection{Schottky barrier height mapping}
\label{sec:mapping}
\begin{figure*}
  \includegraphics[width=\textwidth]{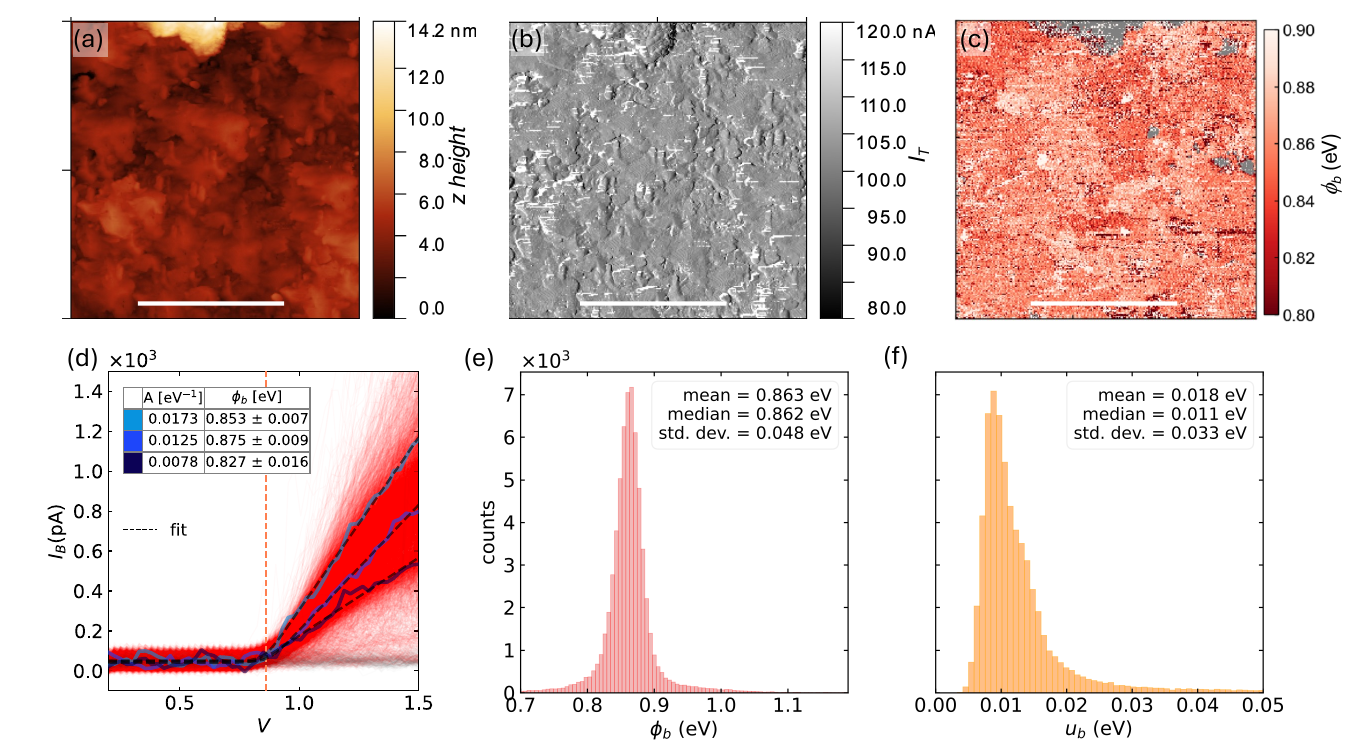}%
  \caption{\label{fig:7}%
  Schottky barrier map of a region of a Au/Si diode. White inset lateral bars: 500 nm.
(a) STM topography, $z$, of the Au anode surface ($V = 0.2$~V, $I_T = 100$~nA, $1\times1~\mu$m$^2$). (b) Simultaneous tunneling current, $I_T\simeq100$~nA, in constant-current mode, which is held near constant by STM $z$-feedback during scanning. (c) The concurrent Schottky barrier map, determined by BK model fits to the 65,536 BEEM spectra acquired at each pixel in the image area (51 points per spectrum, 1~ms sampling period). (d) A uniformly dispersed subset (7,281) of the BEEM spectra illustrating the variation in the local transmission, $A$, and/or barrier. The three blue-hue curves, with BK model fits, are spectra matching the mean transmission, and one standard deviation above and below the mean. The inset table shows these spectra's best-fit parameters and standard errors. The vertical red line indicates the mean $\phi_b=0.86\pm0.05$~eV. In panels (c) and (d), gray curves or pixel values indicate spectra for which the BK fit goodness-of-fit criteria are not met, typically owing to $I_B$ below the RMS noise. (e) Schottky barrier height distribution and (f) fit standard error distribution for the mapping.
  }
\end{figure*}

We map the barrier over a $\mu$m-scale region of the Au/Si diode with the same spectroscopy conditions as in Fig.~\ref{fig:6}: 51 points from $V=0.2$ to 1.5~V, at $I_T=100$~nA and $T=300$~K. During barrier mapping over a region, we record the coincident STM topography ($z$) under $z$-feedback with constant current, Fig.~\ref{fig:7}(a), along with $I_T$ as an error signal indicating any STM $z$-feedback issues, Fig.~\ref{fig:7}(b). At each image pixel, we record an $I_B(V)$
spectrum (51 points, 1~ms/point, $256\times256$~pixels), yielding a
spectral cube ($x$, $y$, $I_B(V)$). Next, a nonlinear
regression on all ($x$, $y$, $I_B(V)$) to the BK model yields the barrier map ($x$, $y$,
$\phi_b$), Fig.~\ref{fig:7}(c), from all the $I_B(V)$ spectra in Fig.~\ref{fig:7}(d). Figures~\ref{fig:7}(e) and (f) show the distributions of barriers and of the fit standard error, $u_b$, respectively. The fitting also returns maps of other fit parameters, such as the BK model transmission, $A$, and various standard errors of the fits, shown in Fig.~S8.

The Schottky barrier map ($x$, $y$, $\phi_b$),
Fig.~\ref{fig:7}(c), shows spatial variations around a mean value 0.86$\pm0.05$~eV. This sits above the Schottky barrier of $0.79\pm0.01$~eV (ideality factor 1.2) returned by fitting the diode equation to the macroscopic $I$--$V$ of the overall device [Fig.~S3(b)].  The barrier difference is expected because diode current depends exponentially on barrier, so a macroscopic $I$--$V$ returns a spatial average weighted toward any low-barrier patches while BEEM reads the local value. Prior work on Au/Si reports BEEM barriers of 0.86--0.92~eV at different locations, against 0.85~eV by $I$--$V$.~\cite{Kaiser1988} Other groups have since measured similar barrier-height relationships for Au/Si(001) independently\cite{balsanoschottky}. For a Gaussian barrier distribution of standard deviation $\sigma_\phi$, the $I$--$V$ barrier is lowered by $\sigma_\phi^2/(2\kB T)$~\cite{Werner1991}. Here, our 48~meV standard deviation, Fig.~\ref{fig:7}(e), might account for an estimated 45~meV of the 70~meV difference, although note that the BEEM barrier distribution is not strictly Gaussian and significantly weighted by long tails far from the mean, pointing to future tests for Tung-type models, instead. The patterns in the $\phi_b$ spatial distribution, Fig.~\ref{fig:7}(c) hint at grain-to-grain $\phi_b$ inhomogeneity, suggested by visual comparison to panel (a) and more clearly underlined by a BEEM transmission, $A$, fit parameter map shown in Fig.~S8(b).

\section{Discussion}
\label{sec:discussion}
The barrier mapping test shows how far the measurement speed can be pushed in a realistically noisy scenario, while maintaining reasonable precision and sensitivity. The barrier spread, 48~meV (standard deviation), is about four times the median fit standard error, 11~meV [Fig.~\ref{fig:7}(e) and (f)], so single pixels resolve meaningful barrier variation. This median exceeds the 6~meV found at a single location in Fig.~\ref{fig:6} mainly because the transmission varies across the map: $u_b$ scales as $1/A$, and rises from 7 to 16~meV as $A$ falls from 0.0173 to 0.0078~eV$^{-1}$ in Fig.~\ref{fig:7}(d). The same inverse relation is visible across the full maps of $A$ and $u_b$ [Fig.~S8(b),(c)]. With the amplifier bandwidth fixed, a shorter dwell does not raise $\sigma_B$, because each point is a single sample of the full noise bandwidth. The limit is instead the amplifier's \SI{145}{\micro\second} response time, $R_{feedback}C_{feedback}$, over which $I_B$ lags the continuous voltage ramp; this lag shifts the apparent barrier by about 4~meV at the present rate (26~mV per 1~ms) and by 11~meV, equal to the median fit error, at three times the speed. Going faster requires a wider bandwidth, which raises $\sigma_B$. From Eq.~\eqref{eq:sigmavb}, it is clear that more subtle $\phi_b$ spatial variations will become more difficult to see as single pixels no longer resolve the variation at significantly faster measurement speeds. 

Millimeter-sized Schottky barrier diodes at $T=300$~K are, in our experience, overwhelmingly
Johnson-equivalent noise sources with minimal noise-gain peaking. The exception
is a diode whose zero-bias resistance, $R_{source}$, is large enough that its Johnson noise falls
below the noise-gain contribution, as in the series of smaller-area diodes,
where the bond pads keep $C_{shunt}$ nearly fixed while $R_{source}$ increases with decreasing anode area. For
primarily capacitive samples, such as MOS capacitors, the zero-bias capacitance
must be kept low to limit noise peaking, as the measurements with various
capacitive loads show.
Low capacitance alone is not sufficient, however: in most of our MOS capacitors, thermal noise from lossy elements, such as interface traps or parasitic resistance, dominates (Sec.~S2 of the supplementary material), so low-loss structures are also needed.
In either case, the noise floor set by the sample fixes
the minimum detectable $I_B$ and, because it persists above threshold, the
minimum noise to include when propagating errors into BK or LP barrier fits.
Injection from $I_T$ fluctuations ($r_{BT}$ approaching 0.3) rarely dominates,
because $I_T$ is stabilized by feedback and by tip preparation, so the barrier
can be fit over a sweep range where the sample-set noise floor dominates.

We demonstrate that optimized sample-circuit configurations benefit BEEM
Schottky barrier mapping where minimizing noise improves the energy resolution, offering higher speed and fidelity when acquiring larger datasets.%\todo{is our energy resolution better than the literature, or do we have data from before the noise improvements? This might just need more clarifying text to stat improved energy resolution for a given speed -EMA} 
Recent studies report 10--120~s to acquire a single spectrum\cite{Rogers2019,Buzio2020},
so the $65{,}536$ spectra in a $256\times256$ pixel map would take roughly
180--2180~h. Groups therefore often reserve barrier mapping for small grids or abandon it in favor of a few select points. The dense map of Fig.~\ref{fig:7} takes under an hour, and could be sped up by roughly a factor of 3 before latency becomes evident in $I_B(V)$ sweeps up and down.

For the $\phi_b=0.79$~eV and $n=1.16$--$1.20$ measured here over a millimeter-sized diode, the 70~meV gap to the BEEM mean implies a device-scale barrier spread of about 60~meV in the Werner--G\"{u}ttler picture~\cite{Werner1991}. This lies below the 0.07--0.09~eV that Dobro\v{c}ka and Osvald associate with $n=1.1$--$1.2$~\cite{dobro1994}, consistent with series resistance contributing to $n$, and above the 48~meV we map over 1~$\mu$m$^2$, consistent with additional low-barrier regions outside the mapped area.

\section{Conclusions}
\label{sec:conclusions}
A circuit model that places the sample, wiring and amplifier noise on a common input-referred footing identifies the two mechanisms that set the BEEM noise floor: Johnson-like noise from the sample resistance and noise-gain peaking from the sample, bond-pad and cable capacitance. The resulting design rules are to shorten the coaxial run, raise the sample resistance and reduce the junction area. With a short coaxial run, the noise floor with no sample connected is 5~fA/Hz$^{1/2}$, near the 4.3~fA/Hz$^{1/2}$ TIA limit. On a millimeter-scale Au/Si diode at $T=300$~K, where the diode's Johnson noise dominates, the instrument gives 6~meV barrier precision (fit standard error, or 9~meV standard deviation across 100 repeat measurements) at 1~ms per point and a $256\times256$-spectrum barrier map in under an hour. The map resolves a 48~meV barrier spread against an 11~meV median fit error, and comparison with the macroscopic $I$--$V$ curve will serve future direct tests of $\phi_b$-inhomogeneity models, e.g., Werner--G\"{u}ttler. For a smaller, \SI{9}{\mega\ohm} diode, the model predicts about five times less integrated noise, so there is room for further gains in speed or precision. We recommend these design rules to groups bringing BEEM online on commercial STMs. Future work will apply BEEM to MOS-based structures and their implications for device performance.

\section*{Supplementary Material}
\phantomsection\label{sec:suppmat}

See the supplementary material for (S1) the spectral composition of the current noise of Schottky diodes with 4~mm, 100~\textmu m, 25~\textmu m, and 5~\textmu m anodes and of the amplifier baseline, divided into $1/f$, white, 60~Hz-harmonic, and other peak contributions; (S2) the fabrication of the MOS capacitors, their measured noise spectra, and an equivalent-circuit model of that noise, with fitted parameters and a noise budget; (S3) probe-station $I$--$V$ characteristics of the diodes used in Figs.~\ref{fig:1}, \ref{fig:5}, \ref{fig:6}, and~\ref{fig:7}, with the fitted barrier heights, ideality factors, and series resistances, the $C$--$V$ characteristic of the diode used in Figs.~\ref{fig:1} and~\ref{fig:5}, and the differential resistance versus bias of all diodes measured; (S4) example simultaneous $I_T$ and $I_B$ time traces and the definition of the $I_B$--$I_T$ cross-correlation coefficient, $r_{BT}$, plotted in Fig.~\ref{fig:5}(d); and (S5) the repeated $I_B(V)$ spectra and the distributions of best-fit $\phi_b$ and $u_b$ behind Fig.~\ref{fig:6}, together with maps of the best-fit $\phi_b$ and $A$, and of their standard errors, for the barrier map in Fig.~\ref{fig:7}.

\begin{acknowledgments}
The authors acknowledge valuable discussions with Prof. Vincent LaBella
(SUNY-Albany) and Alec Talin (Sandia-CA), as well as Mihai Negoita (Sandia-NM) for a critical reading of the manuscript.
This work was performed at the Center for Integrated Nanotechnologies, a User Facility operated for the U.S. Department of Energy (DOE) Office of Science
(SC). This work was funded in part (BEEM wire-up and samples) by the Materials Characterization and Quantum Performance: Correlation and Causation (MQC) program of the Air Force Office of Scientific Research (AFOSR) and the Laboratory for Physical Sciences (LPS). Part of this work (data analysis and writing) was supported by the Laboratory Directed Research and Development program (project 236949) at Sandia National Laboratories, a
multimission laboratory managed and operated by National Technology and
Engineering Solutions of Sandia LLC, a wholly owned subsidiary of Honeywell
International Inc. for the U.S. Department of Energy's National Nuclear
Security Administration under contract DE-NA0003525.
This paper describes objective technical results and analysis. Any subjective
views or opinions that might be expressed in the paper do not necessarily
represent the views of the U.S. Department of Energy or the United States
Government.
\end{acknowledgments}

\section*{Author Declarations}

\subsection*{Conflict of Interest}

The authors have no conflicts to disclose.

\subsection*{Author Contributions}

S. Lilak: methodology (equal); investigation (equal); formal analysis; writing -- original draft (lead).
D. Mehta: methodology (equal); investigation (equal); formal analysis; writing -- original draft.
L. Diaz: investigation.
E. M. Anderson: investigation; writing -- review \& editing.
S. W. Schmucker: investigation; writing -- review \& editing.
K. Saini: investigation.
C. T. Harris: resources.
D. M. Campbell: investigation.
C. R. Allemang: investigation; supervision.
M. P. Lilly: software; resources; project administration.
S. Misra: funding acquisition (equal); project administration; conceptualization; writing -- review \& editing.
E. Bussmann: funding acquisition (equal); project administration; conceptualization; writing -- original draft.

\section*{Data Availability}

The data that support the findings of this study are available from the corresponding author upon reasonable request.

\bibliography{Sam_1-v8}

\clearpage
\appendix

\input{SI-v8}

\end{document}

%% file: SI-v8.tex
\definecolor{draftmark}{rgb}{0.72,0.15,0.15}
\definecolor{slotgray}{rgb}{0.45,0.45,0.45}
%\newcommand{\hl}[1]{\textcolor{draftmark}{#1}}
%\newcommand{\cn}[1]{\textsuperscript{\textcolor{slotgray}{[#1]}}}
%\newcommand{\figbox}[2]{%
%  \setlength{\fboxsep}{0pt}%
%  \fbox{\parbox[c][#1\textwidth][c]{\dimexpr\textwidth-2\fboxrule\relax}{%
%    \centering\small\itshape\textcolor{slotgray}{#2}}}}

% Captions set justified across the full width (REVTeX centres short ones).
\makeatletter
\long\def\@makecaption#1#2{%
  \par
  \vskip\abovecaptionskip
  \begingroup
    \small\rmfamily
    \samepage
    \flushing
    \let\footnote\@footnotemark@gobble
    \@make@capt@title{#1}{#2}\par
  \endgroup
  \vskip\belowcaptionskip
}%
\makeatother

\graphicspath{{figs/}{figs/}}

\renewcommand{\thefigure}{S\arabic{figure}}
\renewcommand{\thetable}{S\arabic{table}}
\renewcommand{\theequation}{S\arabic{equation}}
\renewcommand{\thesection}{S\arabic{section}}

%\draft  % uncomment to mark overfull lines with a black rule in the margin

%\begin{document}

Supplementary material for ``Noise, precision, and speed in Schottky barrier mapping by ballistic
electron emission microscopy''

This supplementary material accompanies the main article. Section~S1 breaks down the current noise of Schottky barrier diodes with 4~mm, 100~\textmu m, 25~\textmu m, and 5~\textmu m anodes, and of the amplifier baseline, into $1/f$, white, 60~Hz-harmonic, and other peak contributions. Section~S2 describes the fabrication of the MOS capacitors, their measured noise spectra, and an equivalent-circuit model of that noise, with fitted parameters and a noise budget. Section~S3 gives probe-station $I$--$V$ characteristics of the diodes used in Figs.~1, 5, 6, and 7 of the main text, with the fitted barrier heights, ideality factors, and series resistances, the $C$--$V$ characteristic of the diode used in Figs.~1 and 5, and the differential resistance versus bias of all diodes measured. Section~S4 shows example simultaneous $I_T$ and $I_B$ time traces and defines the $I_B$--$I_T$ cross-correlation coefficient, $r_{BT}$. Section~S5 shows the repeated $I_B(V)$ spectra, and the distributions of best-fit $\phi_b$ and $u_b$ versus sampling period, that underlie Fig.~6 of the main text, together with maps of the best-fit $\phi_b$ and $A$, and of their standard errors, for the barrier map in Fig.~7.

\section{Noise power contributions in Schottky barrier diodes}
\label{sec:S1}

\begin{figure*}[h!]
  \centering
  \includegraphics[width=\textwidth,height=\textheight,keepaspectratio]{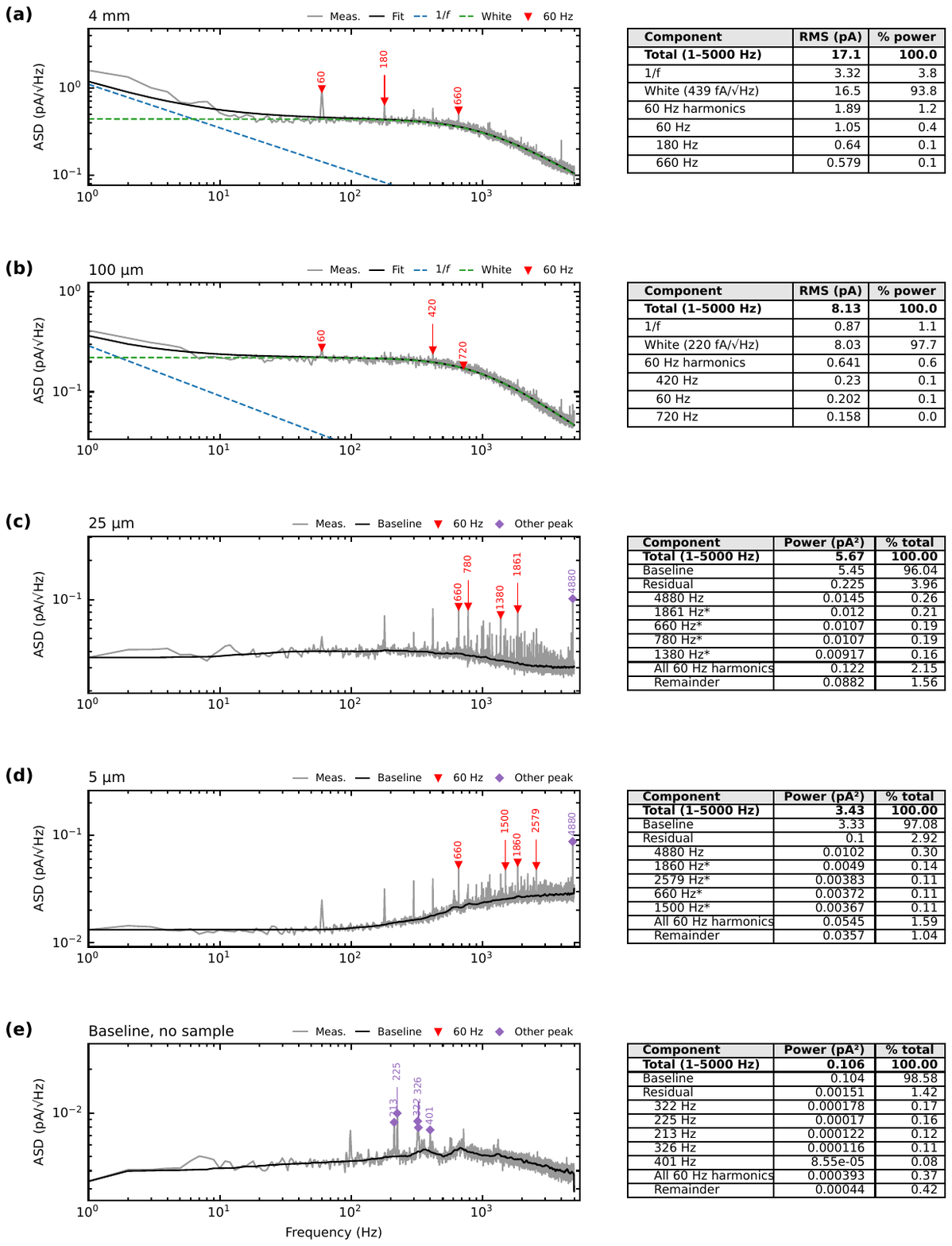}
\end{figure*}

\clearpage

\begin{figure*}[t]
  \caption{Spectral composition of the current noise of Schottky barrier diodes of decreasing
  size, showing how the integrated noise divides among a smooth $1/f$ and white background and
  discrete peaks, including the 60~Hz mains harmonics.
  Each row shows the amplitude spectral density (ASD, pA/$\rtHz$; gray) on the left
  and the corresponding noise-power table on the right for the
  (a)~4~mm, (b)~100~\textmu m, (c)~25~\textmu m, and (d)~5~\textmu m diodes, and
  (e)~the amplifier baseline with no sample. All spectra are referred to the input current; the
  voltage ASD in (a) was divided by the $10^{9}$~V/A transimpedance gain.
  In (a) and (b) the spectrum is fitted (black) by the sum of a $1/f$ term with the exponent
  fixed at one (blue dashed) and a white term with a low-pass roll-off (green dashed); the
  tables give the rms noise (integrated over 1--5000~Hz) of each component, the combined
  excess over the fit within $\pm 2$~Hz of the multiples of 60~Hz (red triangles, the three largest
  labeled in Hz), and the share of the total noise power. The white floors are 439 and
  220~fA/$\rtHz$ in (a) and (b), respectively.
  The spectra in (c)--(e) are not described by this model, so the smooth background
  (black) is instead a running median with the 60~Hz lines masked, and the tables
  give noise power (pA$^2$, the integrated power spectral density) rather than rms values.
  Each table lists the total power, the power explained by the baseline, and the residual
  (total minus baseline). The residual is resolved into the five strongest peaks at any frequency,
  ranked by their excess power within $\pm 2$~Hz, where red triangles and an
  asterisk mark multiples of 60~Hz and purple diamonds mark all other peaks. It also lists
  the combined power of all 60~Hz harmonics and the remainder, which is the residual
  minus the harmonics and the non-60~Hz peaks listed. Since the harmonic and listed-peak
  powers overlap, they should not be added. The rms values in (a) and (b) add in quadrature and the powers in (c)--(e) add directly; the fits are
  approximate, so the rows need not sum exactly to the totals.}
  \label{fig:asd_summary}
\end{figure*}

\section{Noise model of MOS capacitors}
\label{sec:S2}

Metal-oxide-silicon (MOS) capacitors used in BEEM noise measurements were fabricated using a recipe comparable to that for the Schottky barrier diodes described in the main text. To form a dielectric for the capacitors, we grew a 17 nm-thick dry thermal SiO$_2$ on the Si prior to deposition of the anode metal layers (5 nm-thick Au over 2 nm-thick Ti) and bond pads (Au/Ti). The capacitors have circular anodes of three diameters (0.15, 0.3, 1 mm). The measured noise from the MOS capacitors is much higher than the thermal noise of any single resistance consistent with their leakage current, and its spectrum has a hump between about \SI{100}{Hz} and \SI{2}{kHz} that does not follow an $R$--$C$ roll-off. A lossy capacitor generates thermal noise, while a lossless capacitor generates none. The observed non-monotonic excess noise therefore indicates frequency-dependent loss in the devices. In a MOS structure, one source of such loss is the capture and emission of carriers by traps at the interface between the oxide and the semiconductor, with interface-state density $D_{it}$. In the equivalent circuit, we describe these by a trap capacitance $C_{it}=q^2D_{it}$ in series with a resistance $R_{it}$, with time constant $\tau_{it}=R_{it}C_{it}$. While a single trap level could produce a peak in the conductance, real interfaces produce a continuum of traps with a spread of time constants.

\begin{figure*}[b!]
  \includegraphics[width=\textwidth]{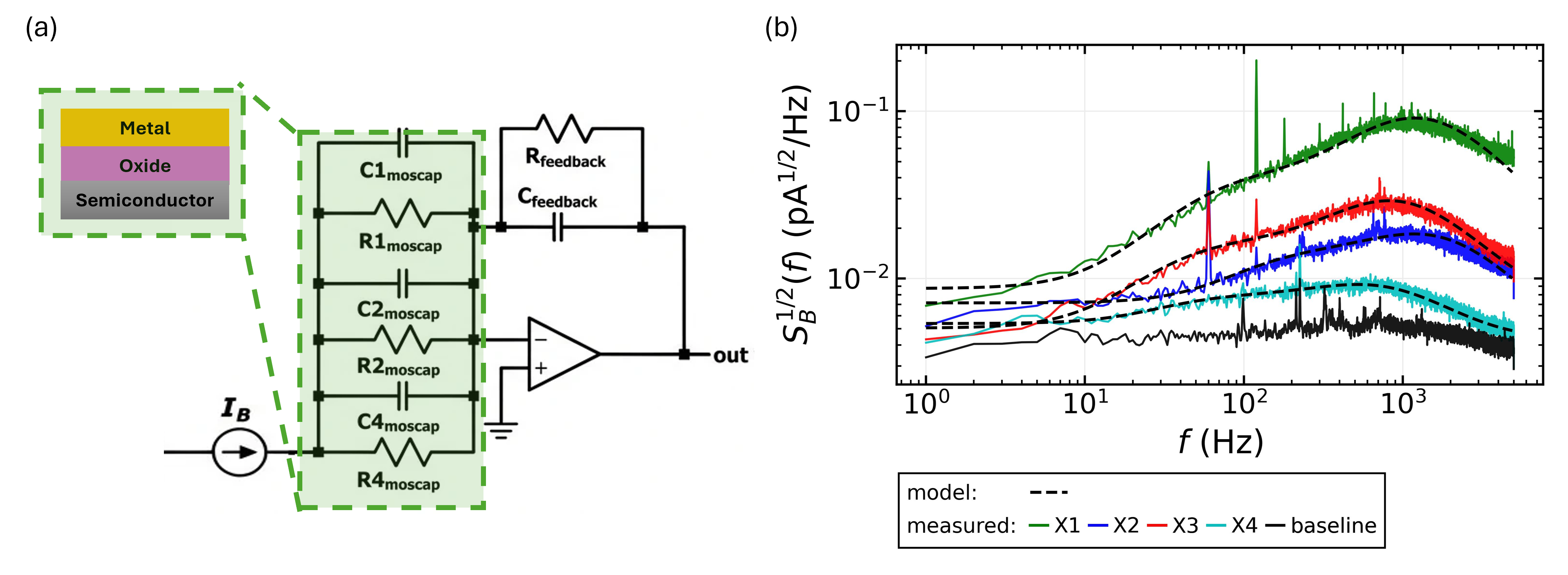}%  (Word: image5.png)
  \caption{\label{fig:S2}%
  Noise of the fabricated MOS capacitors. (a) Equivalent-circuit model of a MOS capacitor at the TIA input. (b) Measured and modeled noise spectra, $S_B^{1/2}(f)$, of the MOS capacitors (the 5, 50, and 200~pF curves are X1 to X3 in Table~\ref{tab:mos}), with the amplifier baseline.}
\end{figure*}

We approximate this by a leakage resistance $R_1$ and capacitance $C_1$ in parallel with two series $R$--$C$ branches ($R_2$--$C_2$ and $R_4$--$C_4$), whose parameters we fit for each device:
\begin{equation}
  Y_{\mathrm{in}} = \frac{1}{R_1} + \mathrm{j}\omega C_1 + \sum_{k=2,4}\frac{\mathrm{j}\omega C_k}{1+\mathrm{j}\omega R_k C_k}.
  \label{eq:ymos}
\end{equation}
We take the capacitance $C_1$ as the zero-bias device capacitance (5, 50, and \SI{200}{pF} for X1 to X3) plus the \SI{55}{pF} of wiring and amplifier input capacitance. The fitted trap time constants $\tau_k=R_kC_k$ lie between \SI{0.08}{ms} and \SI{4.6}{ms}, corresponding to loss peaks between \SI{35}{Hz} and \SI{2}{kHz} (Table~\ref{tab:mos}). 

\begin{table*}[t]
\centering
\caption{Fitted MOS capacitor parameters and noise budget (share of integrated noise power, \SIrange{1}{5000}{Hz}).}
\label{tab:mos}
{\setlength{\tabcolsep}{4pt}% tighter columns, but keep normal font size
\begin{tabular*}{\textwidth}{@{\extracolsep{\fill}}lrrrrrrrr}
\toprule
Sample & $R_1$ (\si{\ohm}) & $C_1$ (pF) & $R_2$ (\si{\ohm}) & $C_2$ (pF) & $R_4$ (\si{\ohm}) & $C_4$ (pF) & $R_2$--$C_2$ & $R_4$--$C_4$ \\
\midrule
X1 & \num{2.9e8} & 60  & \num{1e7}   & 281  & \num{4e5}   & 273  & 9.9\%  & 89.3\% \\
X2 & \num{5.1e8} & 105 & \num{9.9e7} & 13.2 & \num{8e6}   & 9.64 & 20.1\% & 70.6\% \\
X3 & \num{2.4e9} & 255 & \num{6.5e7} & 66.1 & \num{9e6}   & 24.1 & 18.0\% & 72.6\% \\
X4 & \num{1.6e9} & 176 & \num{4.7e8} & 9.81 & \num{2.9e8} & 1.26 & 22.9\% & 25.8\% \\
\bottomrule
\end{tabular*}}
\end{table*}

The model also gives the contribution of each element to the noise. The trap branches produce 91 to 99\% of the integrated noise power in X1 to X3, with the $R_4$--$C_4$ branch the largest at 71 to 89\%. The leakage resistance $R_1$ contributes at most 7\% and the amplifier current noise at most 1.3\%. The exception is X4, whose trap branches are weak: they contribute 49\%, and the amplifier voltage noise, feedback resistor and leakage resistance supply the rest. Because the thermal terms in Eq.~(2) of the main text are additive, this decomposition is exact within the model.

The noise data constrain the fitted parameters only partly. The integrated noise is sensitive mainly to the frequency and height of each loss peak, i.e.\ to $\tau_k$ and $C_k/2$, and only weakly to $R_k$ and $C_k$ separately; $C_2$ in particular has almost no influence. We therefore regard the branches as a lumped description of the trap loss, not as two discrete defect levels. For X2 to X4 the larger of the two peak conductances, $G_p/\omega=C_k/2$, is 0.04 to 0.17 of the device capacitance, as expected when the trap capacitance acts behind the oxide capacitance. For X1 the branch capacitances (about \SI{280}{pF} each) are roughly 55 times its \SI{5}{pF} device capacitance, which interface traps behind the oxide cannot account for. The loss in X1 is thus more likely dominated by a parasitic contribution, such as contact or holder resistance with stray capacitance, than by interface traps alone. Distinguishing these origins requires conductance--frequency measurements ($G_p/\omega$ from \SI{10}{Hz} to \SI{100}{kHz}) and noise measured as a function of gate bias, where trap noise should change and a parasitic should not.

\section{Diode $I$--$V$ and $C$--$V$ characteristics}
\label{sec:S3}

\begin{figure*}[h!]
    \centering
    \includegraphics[width=\textwidth]{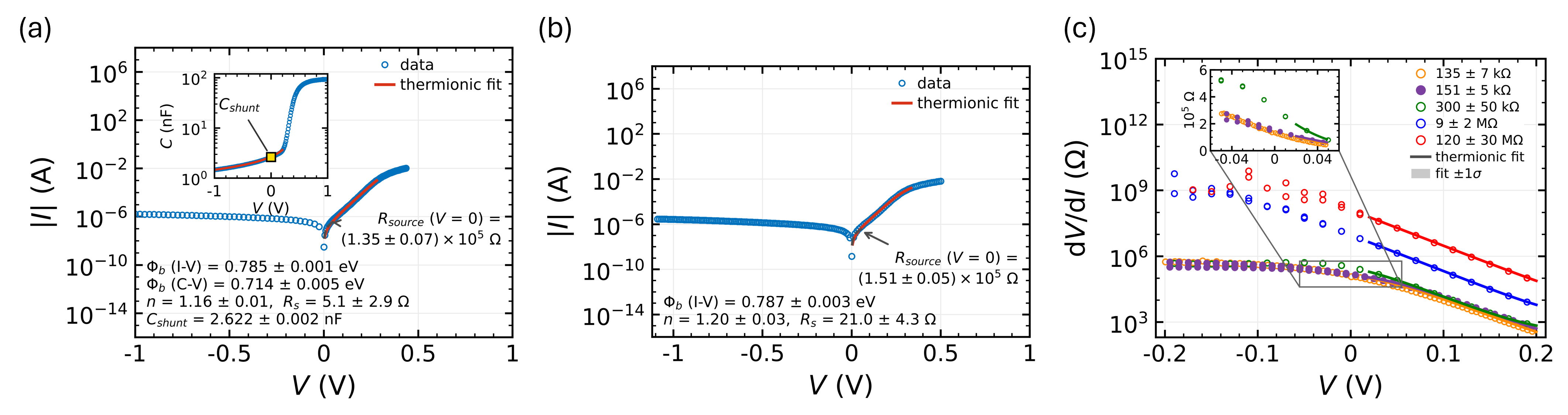}
    \caption{(a) Probe-station $I$--$V$ and $C$--$V$ characteristics of the diode used in Figs.~1 and 5 of the main text. A thermionic-emission fit to the $I(V)$ curve gives a Schottky barrier of 0.785~eV, an ideality factor $n=1.16$, and a series resistance of \SI{5.1}{\ohm}; the zero-bias resistance is $R_{source}=\SI{135}{\kilo\ohm}$. Inset: $C(V)$ of the same diode; a Mott--Schottky least-squares fit of $1/C^2$ against voltage over the reverse-bias (depletion) range gives a Schottky barrier of 0.71~eV. (b) Probe-station $I$--$V$ characteristics of the diode used in Figs.~6 and 7 of the main text. A thermionic-emission fit gives a Schottky barrier of 0.787~eV, an ideality factor $n=1.20$, and a series resistance of \SI{21.0}{\ohm}; the zero-bias resistance is $R_{source}=\SI{151}{\kilo\ohm}$. (c) Differential resistance, $dV/dI$, versus bias for all diodes measured. The value at zero bias, $R_{source}$, sets each diode's Johnson noise.}
    \label{fig:S3}
\end{figure*}

\section{Noise cross-correlations between $I_B$ and $I_T$}
\label{sec:S4}

\begin{figure*}[h!]
\centering
  \includegraphics[width=\textwidth]{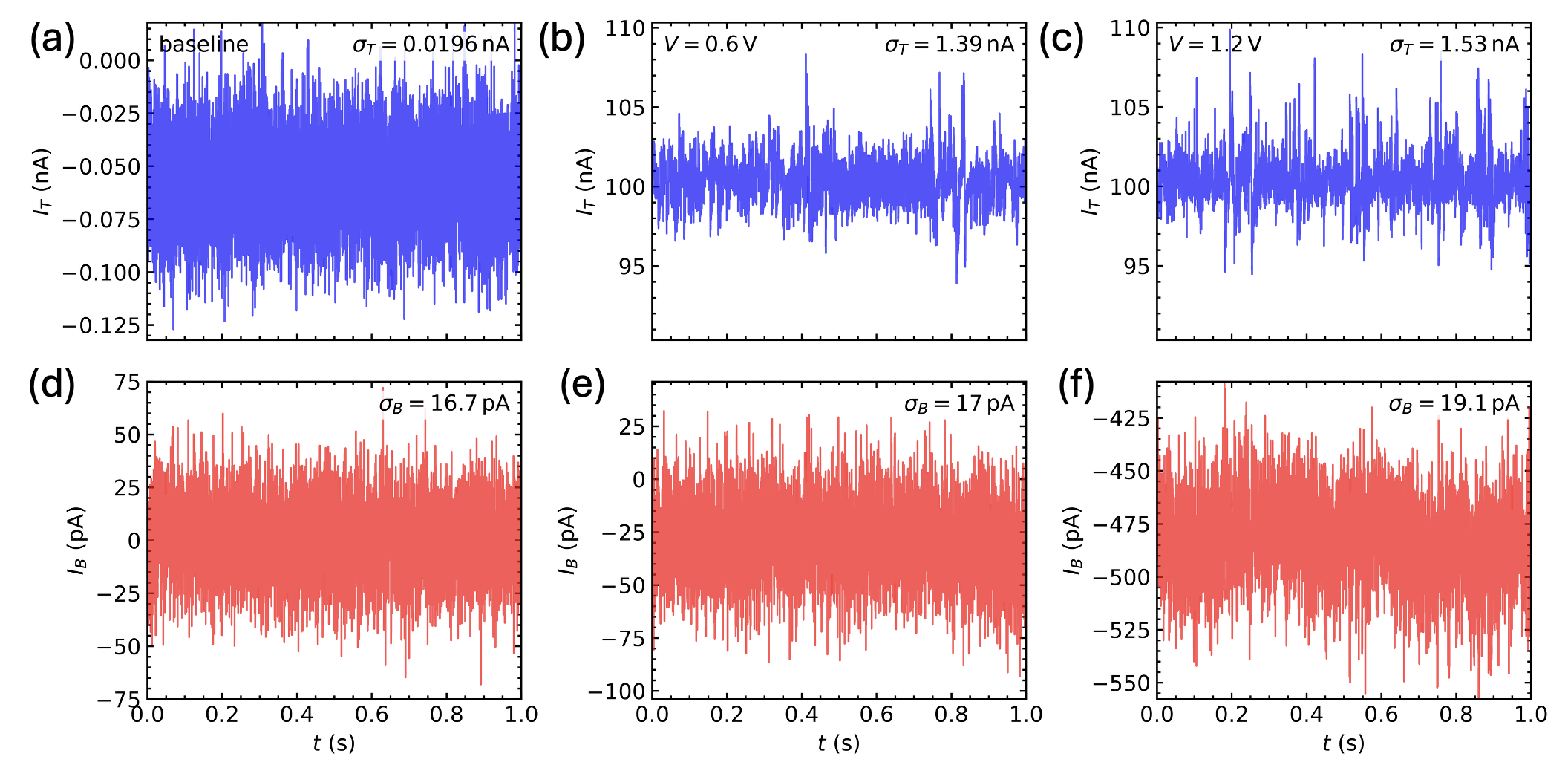}
  \caption{\label{fig:S4}%
  Noise during BEEM spectroscopy shown in randomly selected time traces of simultaneous $I_T$ and $I_B$ under various tunneling $V$ conditions, selected from the 20-trace data sets used for the noise calculations presented in Fig.~5(b)--(d) of the main text, spanning 1~s and sampled at 10~kHz. Upper row, $I_T$: (a) noise baseline from the STM TIA with the tip retracted and zero tunneling current, with a measurement bandwidth of 10~kHz; (b) a trace with $V=0.6~\mathrm{V}<\phi_b/e$ and the tip within tunneling range under feedback at $I_T=100$~nA; (c) a trace with $I_T=100$~nA with the tip within tunneling range, and $V=1.2$~V, i.e., $V>\phi_b/e$. Lower row, (d)--(f): the corresponding simultaneous $I_B$ traces. The $I_B$--$I_T$ correlation is too weak to see by eye in these traces; it is quantified by $r_{BT}$, defined in this section, which is negligible below the barrier and reaches $\approx0.3$ for $V>\phi_b/e$ [Fig.~5(d) of the main text].}
\end{figure*}

We quantify the correlation between the BEEM current, $I_B$, and the
tunneling current, $I_T$, using the lag-dependent Pearson correlation
coefficient, $r_{BT}(\tau)$. This normalization compares current
fluctuations independently of their DC levels and remains applicable
when a mean current is close to zero, where normalization by the product
of the mean currents would be ill-conditioned.

For each paired record, such as the examples in Fig.~\ref{fig:S4}, we calculate
\begin{equation}
r_{BT}(\tau) =
\frac{
\left\langle
\bigl[I_B(t)-\overline{I}_{B,\tau}\bigr]
\bigl[I_T(t+\tau)-\overline{I}_{T,\tau}\bigr]
\right\rangle_{\Omega_\tau}
}{
\sqrt{
\left\langle
\bigl[I_B(t)-\overline{I}_{B,\tau}\bigr]^2
\right\rangle_{\Omega_\tau}
\left\langle
\bigl[I_T(t+\tau)-\overline{I}_{T,\tau}\bigr]^2
\right\rangle_{\Omega_\tau}
}
}.
\end{equation}
Here, $\Omega_\tau$ denotes the overlapping samples at lag $\tau$,
and we evaluate the means $\overline{I}_{B,\tau}$ and
$\overline{I}_{T,\tau}$ over that overlap.
The coefficient lies between $-1$ and $1$; negative values indicate
anticorrelated and positive values correlated fluctuations.

The plotted quantity is
$\left|\left\langle r_{BT}(\tau)\right\rangle_{\mathrm{records}}\right|$:
the magnitude of the arithmetic mean of the signed coefficients
across paired records, rather than the mean of their magnitudes.
\clearpage
\section{Quantifying noise, speed, and precision}
\label{sec:S5}

\begin{figure*}[h!]
\centering
  \includegraphics[width=0.6\textwidth,height=0.78\textheight,keepaspectratio]{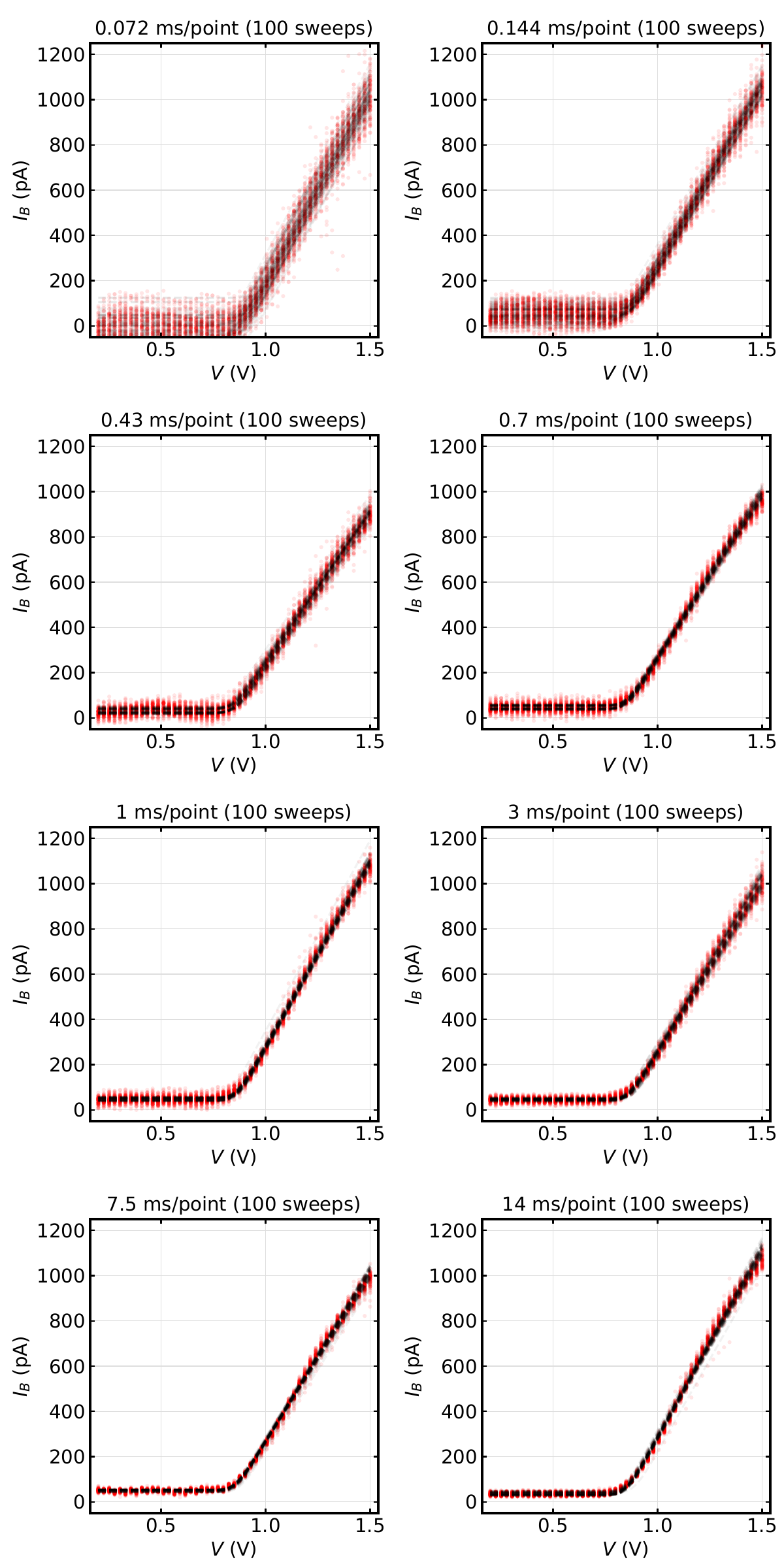}%  
  \caption{\label{fig:S5}%
  Repeated $I_B(V)$ measurements (red points, 100 spectra per panel) with the Bell--Kaiser fit to each spectrum (black dashed lines), for varying sampling periods.}
\end{figure*}

\begin{figure*}
\centering
  \includegraphics[width=0.6\textwidth]{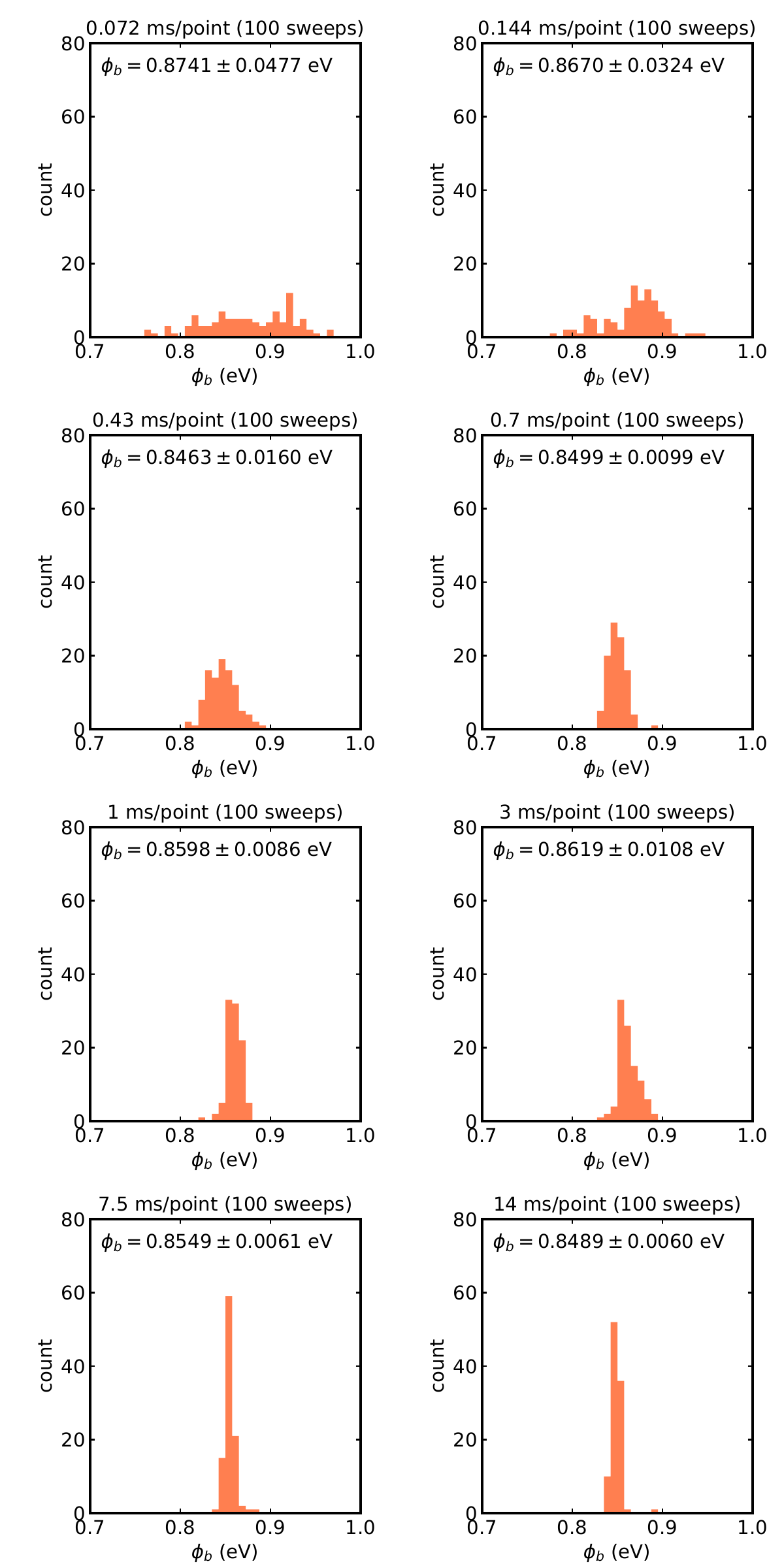}%  
  \caption{\label{fig:S6}%
  Best-fit $\phi_b$ distributions for varying sampling periods derived from the corresponding data in Fig.~\ref{fig:S5}. Each panel gives the mean $\pm$ standard deviation of $\phi_b$ over the 100 fits.}
\end{figure*}

\begin{figure*}
\centering
  \includegraphics[width=0.6\textwidth]{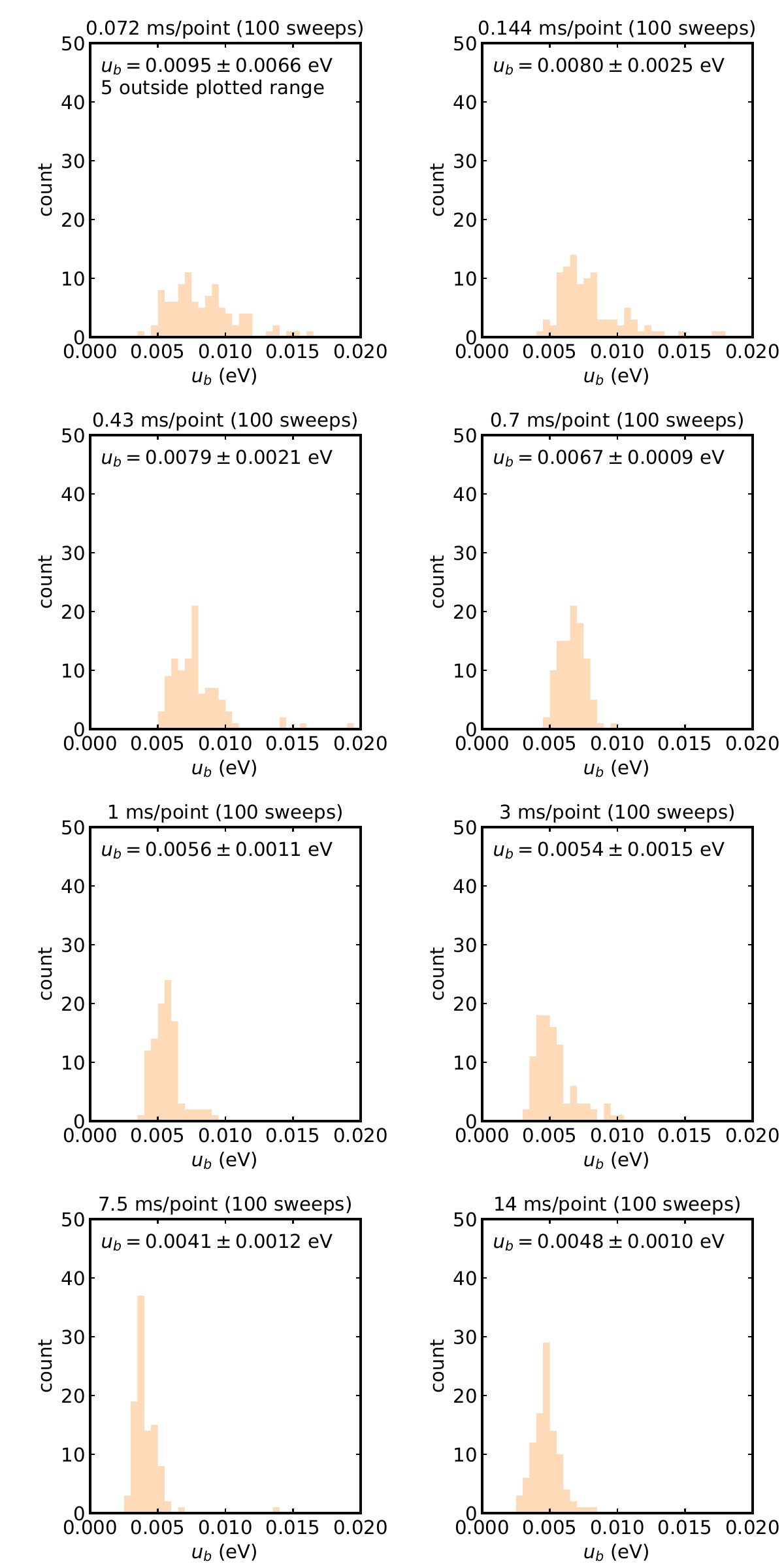}%  
  \caption{\label{fig:S7}
  Best-fit $u_b$ distributions for varying sampling periods derived from the corresponding data in Fig.~\ref{fig:S5}. Each panel gives the mean $\pm$ standard deviation of $u_b$ over the 100 fits; where fits fall outside the plotted range, the panel gives their number.}
\end{figure*}

\begin{figure*}
\centering
  \includegraphics[width=0.8\textwidth]{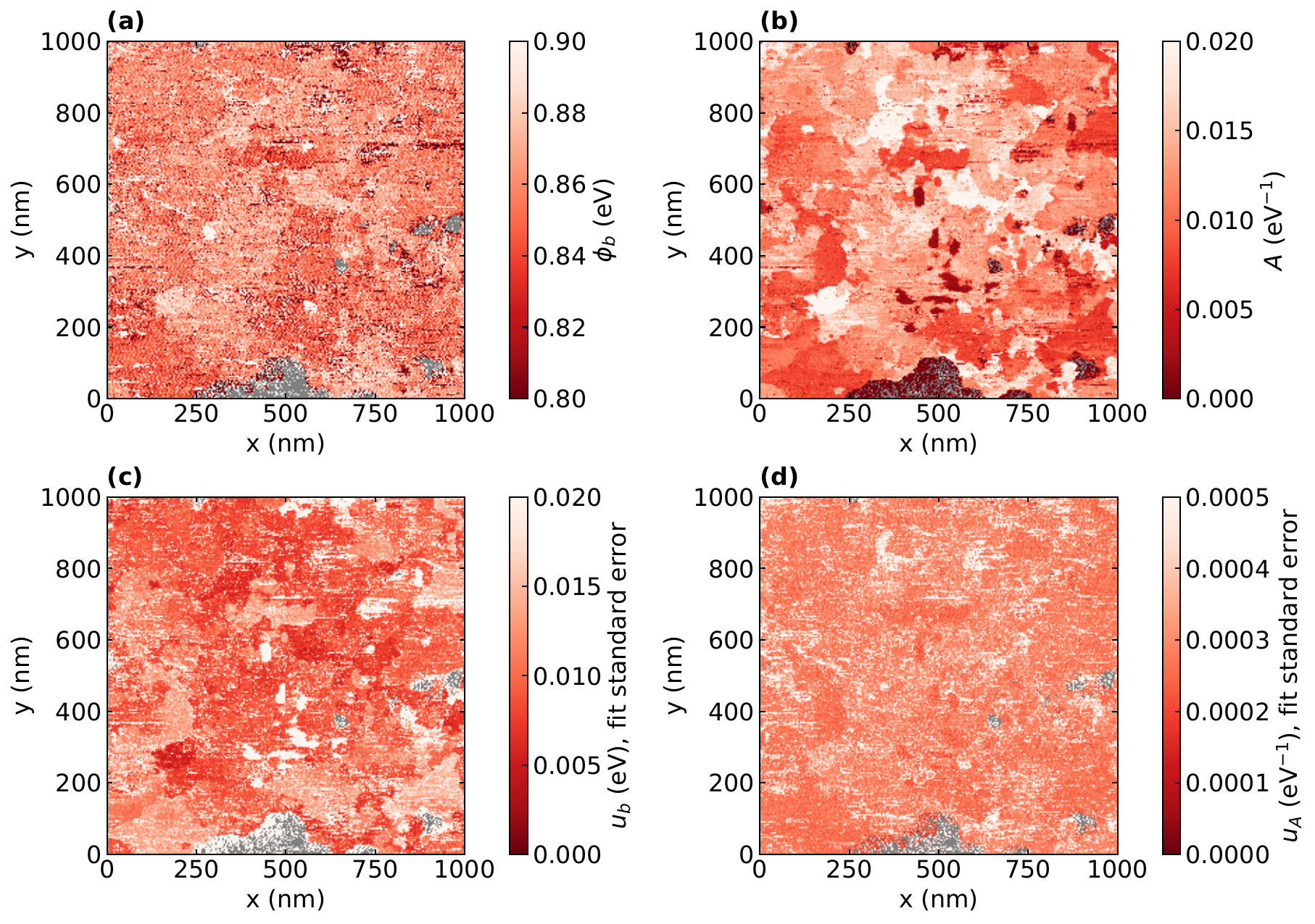}%  
  \caption{\label{fig:S8}
  Spatial distributions of Bell--Kaiser model BEEM fitting statistics for barrier mappings in the main text Fig.~7. The maps are flipped vertically relative to Fig.~7 of the main text. (a) Best-fit $\phi_b$ spatial distribution for Schottky barrier mapping as shown in the main text and repeated here for convenient reference. Image comprises $\phi_b$ extracted by fitting to $256\times256\times51$ spectral points sampled at 1~ms/point, acquired in around 56~min of imaging. (b) Transmission amplitude, $A$, distribution showing how the fit peak $I_B$ varies across the map. (c) Distribution of $u_b$, the standard error of the fit $\phi_b$ values. (d) Spatial distribution of $u_A$, the standard error of the fit to $A$. }
\end{figure*}

%\bibliography{Sam_1}